\documentclass[ASNA,twocolumn]{USG}
\usepackage{anyfontsize}
\usepackage{bm}
\usepackage{epstopdf}
\graphicspath{{figure/}{images/}}
\hypersetup{colorlinks=true,linkcolor=blue,citecolor=blue,urlcolor=blue}
\newenvironment{acknowledgments}{\bmsubsection*{Acknowledgments}}{}
\RemoveFromHook{shipout/after}[USG]

\articletype{RESEARCH ARTICLE}
\journal{Advanced Quantum Technologies}
\startpage{1}
\historydates{}
\articledoi{}
\makeatletter
\apptocmd{\bibfont}{\baselineskip=9.7bp}{}{}
\let\oddhead@titlepage@info\@empty
\let\evenhead@titlepage@info\@empty
\def\head@headings@def#1{\vbox{\hsize=\textwidth\parindent=0pt
  \vskip3.5mm\hrule width\textwidth height .5bp\vskip0bp
  \hbox to\textwidth{#1\dummyalphabet}}}
\def\oddfoot@titlepage@info{\vbox{\hsize\textwidth
  \hrule height .5bp\vskip4bp
  \hbox to\textwidth{{\pagenumfont\itshape\@journal}\hfill
    {\pagenumfont\thepage\ of \@LastPg}}}}
\let\evenfoot@titlepage@info\oddfoot@titlepage@info
\def\evenhead@headings@info{\head@headings@def{\evenpage@headings@def\hfill
  {\pagenumfont\itshape\@journal}}}
\expandafter\patchcmd\csname\string\@@address\endcsname
  {\setcounter{lastauthor}{4}}{\setcounter{lastauthor}{5}}{}
  {\PackageError{aqt}{Affiliation separator patch failed}{}}
\makeatother

\DeclareMathOperator{\Tr}{Tr}
\newcommand{\ket}[1]{\lvert #1\rangle}
\newcommand{\bra}[1]{\langle #1\rvert}

\newcommand{\placeholderfigure}[1]{%
\IfFileExists{#1}{\includegraphics[width=0.95\linewidth]{#1}}{%
\fbox{\begin{minipage}[c][1.55in][c]{0.86\linewidth}
\centering
Figure placeholder\\[0.5em]
\texttt{\detokenize{#1}}
\end{minipage}}}}

\begin{document}

\title{Resource-resolved ergotropic Mpemba effect in self-discharging quantum battery}
\author[1]{Wen-Ming Fan}
\author[1]{Hui-Yu Yang}
\author[1]{Si-Yue Lv}
\author[1,2,3,4]{Kun Zhang}
\author[2,3,4,5]{Yang-Yang Chen}
\author[1,2,3,4]{Xiao-Hui Wang}

\authormark{FAN \textsc{et al.}}
\titlemark{Resource-resolved ergotropic Mpemba effect in self-discharging quantum battery}
\address[1]{School of Physics, Northwest University, Xi'an 710127, China}
\address[2]{Shaanxi Key Laboratory for Theoretical Physics Frontiers, Xi'an 710127, China}
\address[3]{Peng Huanwu Center for Fundamental Theory, Xi'an 710127, China}
\address[4]{Fundamental Discipline Research Center for Quantum Science and Technology of Shaanxi Province, Xi'an 710127, China}
\address[5]{Institute of Modern Physics, Northwest University, Xi'an 710127, China}
\corres{Kun Zhang (\email{kunzhang@nwu.edu.cn}) ~|~ Yang-Yang Chen (\email{chenyy@nwu.edu.cn}) ~|~ Xiao-Hui Wang (\email{xhwang@nwu.edu.cn})}

\abstract[ABSTRACT]{
The ergotropic Mpemba effect describes a counterintuitive relaxation reversal in which a quantum battery with larger initial extractable work can discharge faster than a less charged one, but its resource-resolved mechanism remains unclear. We address this question by analyzing the resource dynamics underlying ergotropy in an analytically tractable single-qubit self-discharging model. Energetic measures that depend only on population inversion, such as stored energy and incoherent ergotropy, do not exhibit a Mpemba crossing, whereas the total ergotropy can display a finite-time reversal due to the nonlinear interplay between population and coherence resources. We analytically derive the exact Mpemba crossing time for general initial states, and construct crossing-time-resolved phase diagrams. By examining how population inversion and energy-basis coherence shape the incoherent and coherent ergotropy components, we identify parameter regions with distinct local driving and suppressing mechanisms. Our results provide a resource-resolved perspective for analyzing the ergotropic Mpemba effect, clarifying its underlying mechanisms, and offer a useful framework for understanding the resource-dependent Mpemba effect.

}

\maketitle

\section{Introduction}
\label{sec:introduction}

The continuing miniaturization and controllability of quantum technologies have stimulated broad interest in quantum thermodynamics, leading to the development of quantum batteries that store and deliver energy by exploiting quantum-mechanical principles \cite{Alicki2013PRE,Campaioli2024Review,Hovhannisyan2013Entanglement}. A central goal in quantum battery research is to understand how quantum resources, such as coherence and entanglement, can enhance charging power \cite{Ferraro2018High,PhysRevResearch.2.023113,PhysRevLett.128.140501,PhysRevLett.118.150601}, energy storage \cite{Yang2023Battery,Wang_2026,PhysRevB.111.085410,PhysRevA.109.012204,sr8x-x2kr,Caravelli2021EnergyStorage,PhysRevA.103.033715}, and the maximum work extractable through cyclic unitary operations, known as ergotropy \cite{allahverdyan2004maximal,PhysRevLett.129.130602,PhysRevLett.122.047702,ptr1-59tv,PhysRevB.109.235432,Dou_2020Closed-loop,PhysRevE.109.064103}. In realistic settings, however, environmental coupling inevitably induces self-discharging, namely the spontaneous depletion of extractable work, which severely limits the storage lifetime of quantum batteries \cite{Pirmoradian2019Aging,Kamin2020NonMarkovian,Song2025Self-Discharging,xu2023charging,carrega2020dissipative,PhysRevE.103.042118,PhysRevE.105.054115,PhysRevA.109.062432}. This raises a central question: how are the quantum resources underlying ergotropy degraded under dissipative dynamics? Clarifying this question is essential for understanding the nonequilibrium stability of charged quantum states and for engineering robust quantum energy storage devices.

Anomalous relaxation phenomena have also drawn widespread attention through the Mpemba effect \cite{EBMpemba_1969}. The classical Mpemba effect was originally identified as the counterintuitive observation that a hotter system can cool faster than a colder one. The concept was later generalized to quantum systems \cite{ares2025quantum}. In Markovian dynamics, this behavior is often traced to the spectral structure of the Liouvillian superoperator \cite{PhysRevA.106.012207}, with examples including thermal \cite{PhysRevLett.127.060401,PhysRevLett.133.140404,PhysRevResearch.6.033330} and symmetry-restoration \cite{murciano2024entanglement,yamashika2024entanglement,liu2024symmetry,turkeshi2025quantum}. Recently, quantum Mpemba effects have been observed in trapped-ion experiments \cite{PhysRevLett.133.010402,PhysRevLett.133.010403,zhang2025observation} and conceptually extended beyond Markovian dynamics to systems with memory effects \cite{PhysRevLett.134.220403,li2025ergotropic,Zhang2026Quantum}. Moreover, a recent resource framework suggests that different Mpemba phenomena can be understood from a unified perspective as Mpemba crossings in the decay of suitably chosen resources or operational measures \cite{Summer2026Resource}.

Building on this resource perspective, relaxation reversals naturally extend to the key thermodynamic measure of quantum batteries, namely ergotropy. Recently, Medina \textit{et al.}~\cite{PhysRevLett.134.220402} introduced the ergotropic Mpemba effect, in which a battery with larger initial ergotropy loses its extractable work faster than a less charged one during spontaneous discharging. More recently, Sapui \textit{et al.}~\cite{sapui2026ergotropicmpemba} studied ergotropic Mpemba crossings in single-qubit quantum batteries and established coherence-based conditions for their occurrence. However, because ergotropy is composed of different quantum resources~\cite{francica2020quantum,Arjmandi2026FrozenErgotropy}, it remains to clarify how the corresponding work components locally drive or suppress the ordering reversal, and how these roles depend on the population configuration at the crossing. To address these questions, we study the generalized amplitude damping dynamics of a single-qubit quantum battery. Although this is a minimal quantum-battery model, it contains both population inversion and quantum coherence resources while remaining exactly analytically tractable~\cite{sapui2026ergotropicmpemba,PhysRevLett.133.180401,Choquehuanca2024QubitErgotropy}.

Within this setting, the ergotropic Mpemba effect reflects a change in how population inversion and coherence determine the ergotropy ordering during relaxation. Because the stored energy and incoherent ergotropy depend only on population inversion, neither measure exhibits a Mpemba crossing. This contrast highlights the measure-dependent nature of the quantum Mpemba effect, in line with recent resource-theoretic findings~\cite{Summer2026Resource}. We recover the established occurrence condition for the ergotropic Mpemba effect in Ref.~\cite{sapui2026ergotropicmpemba} and derive an exact Mpemba crossing time for general initial states. Beyond these occurrence criteria, we use the coherent-incoherent ergotropy decomposition~\cite{PhysRevLett.129.130602,sapui2026ergotropicmpemba,francica2020quantum} to resolve how the two work components contribute locally to the crossing. By resolving the local reversal rate into coherent and incoherent contributions, we determine which component drives or suppresses the crossing in each dynamical regime. Our analysis framework and results provide a resource-resolved perspective complementary to existing interpretations of the Mpemba effect~\cite{PhysRevLett.134.220402,sapui2026ergotropicmpemba,nava2024mpemba}.

The remainder of this paper is organized as follows. In Sec.~\ref{sec:model_and_mpemba}, we introduce the self-discharging dynamics of the open quantum battery and formally define the ergotropic Mpemba effect. In Sec.~\ref{sec:total_ergotropy_mpemba}, we systematically investigate the ergotropic Mpemba crossing, derive the exact analytical conditions for its occurrence, and explore its mechanisms in terms of the underlying quantum resources. In Sec.~\ref{sec:ergotropy_decomposition}, we introduce the coherent-incoherent decomposition of ergotropy and reveal the relaxation behaviors of the two resource components. In Sec.~\ref{sec:dynamical_classification}, we use this decomposition to classify ergotropic Mpemba crossings according to their dominant positive driving components. Finally, a summary of our main findings and concluding remarks is presented in Sec.~\ref{sec:conclusion}. The Appendices contain the analytical derivations used in this work.

\section{Self-discharging quantum battery and the Mpemba effect}
\label{sec:model_and_mpemba}

In this section, we establish the model and theoretical framework used throughout the paper. In Sec.~\ref{subsec:dynamics}, we introduce the self-discharging dynamics of the quantum battery and derive the exact relaxation laws for population inversion and energy-basis coherence. In Sec.~\ref{subsec:mpemba_def}, we formulate the finite-time crossing criterion for the Mpemba effect and summarize the key physical quantities used in the subsequent analysis.

\subsection{Model and self-discharging dynamics}
\label{subsec:dynamics}

We consider a single two-level system as the elementary unit of the quantum battery. The ground and excited states are denoted by $\ket{g}$ and $\ket{e}$, respectively.
Throughout this work, we use the battery Hamiltonian
\begin{equation}
    H_B=\omega \ket{e}\bra{e}
    =\frac{\omega}{2}\left(\mathbb I+\sigma_z\right),
    \label{eq:battery_hamiltonian}
\end{equation}
where $\sigma_z\ket{e}=\ket{e}$ and $\sigma_z\ket{g}=-\ket{g}$.

After charging, environmental coupling can reduce the battery's stored energy, giving rise to self-discharging. We model this self-discharging dynamics as a standard interaction with a finite-temperature bath, namely generalized amplitude damping (GAD)~\cite{carrega2020dissipative,PhysRevE.103.042118}. The density matrix $\rho(t)$ obeys the Lindblad master equation
\begin{equation}
    \dot{\rho}(t) = \mathcal{L}\left(\rho(t)\right) = -i\left[H_B, \rho(t)\right] + \gamma_\downarrow \mathcal{D}\left(\sigma_-\right)\rho(t) + \gamma_\uparrow \mathcal{D}\left(\sigma_+\right)\rho(t),
    \label{eq:GAD_master_equation}
\end{equation}
where $\sigma_-=\ket{g}\bra{e}$, $\sigma_+=\ket{e}\bra{g}$, and the standard dissipator is $\mathcal{D}\left(L\right)\rho=L\rho L^\dagger-\{L^\dagger L,\rho\}/2$. 
The rates $\gamma_\downarrow$ and $\gamma_\uparrow$ describe relaxation and thermal excitation, respectively.
We define the total longitudinal relaxation rate $\Gamma = \gamma_\downarrow + \gamma_\uparrow$.
For a thermal bath at inverse temperature $\beta$, detailed balance gives $\gamma_\uparrow / \gamma_\downarrow = e^{-\beta\omega}$~\cite{BreuerPetruccione2002}.

To solve the master equation explicitly and clarify the relaxation mechanisms of different physical resources, we employ the Bloch representation.
A general qubit state is parametrized as
\begin{equation}
    \rho(t) = \frac{1}{2}\left(\mathbb{I} + x(t)\sigma_x + y(t)\sigma_y + z(t)\sigma_z\right),
\end{equation}
where the Bloch coordinates satisfy $x^2(t) + y^2(t) + z^2(t) \le 1$. For simplicity, the Bloch coordinates of the initial state are denoted by $x_0$, $y_0$, and $z_0$, respectively.

By mapping the density matrix to a four-dimensional column vector in Liouville space, $\ket{\rho(t)\rangle} = (1, x(t), y(t), z(t))^T$, the Lindblad master equation in Eq.~\eqref{eq:GAD_master_equation} can be written explicitly as
\begin{equation}
    \frac{d}{dt} \begin{pmatrix} 1 \\ x(t) \\ y(t) \\ z(t) \end{pmatrix} = 
    \begin{pmatrix} 
    0 & 0 & 0 & 0 \\
    0 & -\Gamma/2 & -\omega & 0 \\
    0 & \omega & -\Gamma/2 & 0 \\
    \Gamma z_\infty & 0 & 0 & -\Gamma 
    \end{pmatrix}
    \begin{pmatrix} 1 \\ x(t) \\ y(t) \\ z(t) \end{pmatrix},
    \label{eq:liouvillian_matrix}
\end{equation}
where $z_\infty$ denotes the steady-state longitudinal population inversion defined by
\begin{equation}
    z_\infty = \frac{\gamma_\uparrow - \gamma_\downarrow}{\Gamma} = -\tanh\left(\frac{\beta\omega}{2}\right).
    \label{eq:z_infty_def}
\end{equation}
Thus, for a finite-temperature positive-temperature bath, one naturally has $-1 < z_\infty < 0$.

By performing a standard spectral decomposition of Eq.~\eqref{eq:liouvillian_matrix} and integrating with respect to the initial condition, we obtain the exact time evolution of the density matrix in the Schr\"{o}dinger picture
\begin{multline}
    \rho(t) = \frac{1}{2}\mathbb{I} + \frac{1}{2}e^{-\frac{\Gamma}{2}t}\left(x_0 \cos\omega t - y_0 \sin\omega t\right)\sigma_x \\
    + \frac{1}{2}e^{-\frac{\Gamma}{2}t}\left(y_0 \cos\omega t + x_0 \sin\omega t\right)\sigma_y \\
    + \frac{1}{2}\left(z_\infty + (z_0 - z_\infty) e^{-\Gamma t}\right)\sigma_z.
    \label{eq:rho_t_exact}
\end{multline}
Equation~\eqref{eq:rho_t_exact} shows that the longitudinal Bloch component $z(t) = \rho_{ee}(t) - \rho_{gg}(t)$ measures the population inversion between the excited and ground states and evolves as
\begin{equation}
    z(t) = z_\infty + (z_0 - z_\infty)e^{-\Gamma t}.
    \label{eq:z_solution}
\end{equation}
Here $\rho_{jk}(t) = \bra{j}\rho(t)\ket{k}$ ($j,k \in \{e,g\}$) denotes the density matrix elements. Positive $z(t)$ indicates a population-inverted active state, whereas $z(t) \le 0$ represents a population-passive state. The dynamics describes self-discharging for $z_0>z_\infty$ and reservoir-induced thermal charging for $z_0<z_\infty$. The quantum coherence is characterized by the transverse Bloch radius, which is defined as
\begin{equation}
    C(t) = \sqrt{x^2(t) + y^2(t)} = C_0 e^{-\frac{\Gamma }{2}t},
    \label{eq:C_solution}
\end{equation}
where $C_0 = \sqrt{x_0^2+y_0^2}$. In the energy eigenbasis, $C(t) = 2|\rho_{eg}(t)|$, matching the $\ell_1$-norm of quantum coherence~\cite{baumgratz2014quantifying}. Positivity of the density matrix constrains the population inversion and coherence according to $-1 \le z(t) \le 1$ and $0 \le C(t) \le \sqrt{1 - z^2(t)}$. The population deviation \(z(t)-z_\infty\) and the coherence amplitude \(C(t)\) decay at rates \(\Gamma\) and \(\Gamma/2\), respectively. An extension with an additional pure-dephasing channel allows the coherence decay rate to be tuned independently without coupling the population and coherence dynamics. We discuss this extended dynamics and its consequences in Appendix~\ref{app:pure_dephasing}.

\subsection{Formal definition of the Mpemba effect}
\label{subsec:mpemba_def}

Having established the self-discharging dynamics of the qubit battery, we now introduce a general framework for defining anomalous relaxation behavior. Let $M_j(t)$ denote a nonnegative energetic or resource measure evaluated for state $j$ ($j=1,2$), with both states evolving under the same dynamical map $\mathcal{L}$. We say that the measure $M$ displays a Mpemba crossing if the state with the initially larger value of $M$ relaxes faster and is overtaken by the state with the initially smaller value~\cite{Summer2026Resource,PhysRevLett.134.220402}. Mathematically, this requires the initial ordering
\begin{equation}
    M_1(0) > M_2(0),
    \label{eq:mpemba_initial_order}
\end{equation}
but there exists a finite crossing time $t^\ast > 0$ such that
\begin{equation}
    M_1(t^\ast) = M_2(t^\ast),
    \label{eq:mpemba_crossing_time_def}
\end{equation}
and the ordering of the measure is strictly reversed for $t > t^\ast$. This definition explicitly excludes a trivial merger into a common asymptotic value without a finite-time ordering reversal. Throughout this work, the Mpemba effect refers to the anomalous relaxation phenomenon, while a Mpemba crossing denotes a finite-time intersection that produces a persistent reversal of the initial ordering. In the subsequent sections, we systematically apply this criterion to four energetic measures of the single-qubit battery: the stored energy $E(t)$, the total ergotropy $\mathcal{W}(t)$, the incoherent ergotropy $\mathcal{W}_{\rm inc}(t)$, and the coherent ergotropy $\mathcal{W}_{\rm coh}(t)$. 

The above operational definition of Mpemba effect is consistent with the resource-theoretic viewpoint developed in Ref.~\cite{Summer2026Resource}. We regard a Mpemba crossing as a property jointly determined by the dynamics and the selected resource-related or operational measure. A key implication is that different resource measures, and even different monotones for the same underlying resource, need not generate the same state ordering or the same crossing behavior. Therefore, in what follows, the absence or presence of a crossing should be understood as a property of the chosen thermodynamic measure together with the dissipative dynamics, rather than as an intrinsic property of the open-system dynamics alone.

\section{The Mpemba Effect of Total Ergotropy}
\label{sec:total_ergotropy_mpemba}

In this section, we investigate whether anomalous relaxation can occur for the energetic measures of the self-discharging qubit battery. In Sec.~\ref{subsec:measures}, we introduce the stored energy and total ergotropy and express them in terms of population inversion and energy-basis coherence. In Sec.~\ref{subsec:mpemba_mechanism}, we compare their relaxation orderings and identify the microscopic origin of the total-ergotropy Mpemba crossing. In Sec.~\ref{subsec:phase_diagram}, we derive the parameter constraints for this crossing and present the exact phase diagram of the Mpemba-active regions.

\subsection{Energetic measures: Stored energy and total ergotropy}
\label{subsec:measures}

The stored energy $E(t)$ represents the energy of the battery with respect to its bare Hamiltonian $H_B$ in Eq.~\eqref{eq:battery_hamiltonian}, and is defined as
\begin{equation}
    E(t) = \Tr\left(\rho(t)H_B\right).
    \label{eq:stored_energy_def}
\end{equation}
Substituting the time-dependent state into Eq.~\eqref{eq:stored_energy_def} yields
\begin{equation}
    E(t) = \frac{\omega}{2}\left(1+z(t)\right).
    \label{eq:stored_energy}
\end{equation}
Equation~\eqref{eq:stored_energy} reveals that the stored energy is a linear function of the population inversion $z(t)$ and is independent of the energy-basis coherence $C(t)$. As we will demonstrate below, this simple dependence precludes any Mpemba crossing during relaxation.

However, from the perspective of quantum work extraction, the stored energy does not faithfully quantify the work that can be unitarily delivered to an external work storage device. The maximum work extractable from a quantum state $\rho(t)$ via cyclic unitary operations is the ergotropy $\mathcal{W}(t)$, defined as~\cite{allahverdyan2004maximal}
\begin{equation}
    \mathcal{W}(t) = \Tr\left(\rho(t)H_B\right) - \Tr\left(\pi(t)H_B\right),
    \label{eq:ergotropy_def}
\end{equation}
where $\pi(t)$ is the passive state unitarily connected to $\rho(t)$. 

For the Hamiltonian in Eq.~\eqref{eq:battery_hamiltonian}, the passive state is obtained by assigning the larger eigenvalue of $\rho(t)$ to the ground state and the smaller eigenvalue to the excited state. The passive-state energy, which represents the unextractable bound energy trapped in the battery, is then
\begin{equation}
    E_{\rm pas}(t) = \Tr\left(\pi(t)H_B\right) = \frac{\omega}{2}\left(1-r(t)\right),
    \label{eq:passive_energy}
\end{equation}
where $r(t)$ represents the Bloch radius of the density matrix $\rho(t)$
\begin{equation}
    r(t) = \sqrt{x^2(t)+y^2(t)+z^2(t)} = \sqrt{z^2(t)+C^2(t)}.
    \label{eq:bloch_radius}
\end{equation}
This gives the total ergotropy
\begin{equation}
    \mathcal{W}(t) = \frac{\omega}{2}\left(r(t)+z(t)\right),
    \label{eq:total_ergotropy}
\end{equation}
or, explicitly in terms of the resources of population inversion $z(t)$ and coherence $C(t)$,
\begin{equation}
    \mathcal{W}(t) = \frac{\omega}{2}\left(\sqrt{z^2(t)+C^2(t)}+z(t)\right).
    \label{eq:total_ergotropy_explicit}
\end{equation}
In contrast to the stored energy, the total ergotropy $\mathcal{W}(t)$ depends nonlinearly on both the population inversion $z(t)$ and the energy-basis coherence $C(t)$. Its ordering therefore need not inherit the order preservation of either resource separately, allowing a Mpemba crossing.

\subsection{The Mpemba effect of the total ergotropy}
\label{subsec:mpemba_mechanism}

Next, we consider two initial states labeled by $j=1,2$, with parameters $(z_{j,0}, C_{j,0})$, evolving under the same self-discharging dynamics described by Eq.~\eqref{eq:GAD_master_equation}. Using the stored energy $E(t)$ in Eq.~\eqref{eq:stored_energy}, the stored-energy difference is
\begin{equation}
\Delta E(t)=E_1(t)-E_2(t)=\frac{\omega}{2}(z_{1,0}-z_{2,0})e^{-\Gamma t}.
\label{eq}
\end{equation}
Thus, apart from the degenerate case $z_{1,0}=z_{2,0}$, the sign of $\Delta E(t)$ is fixed for all finite times. The stored energy therefore cannot exhibit a Mpemba crossing under the self-discharging dynamics.

The situation is different for total ergotropy. The ergotropy difference reads
\begin{equation}
\Delta\mathcal W(t)=\mathcal W_1(t)-\mathcal W_2(t)=\frac{\omega}{2}\big(r_1(t)-r_2(t)+z_1(t)-z_2(t)\big).
\end{equation}
Because the Bloch radius $r_j(t)$ is determined by both population and coherence, the sign of $\Delta\mathcal W(t)$ is not fixed. This provides the necessary flexibility for a Mpemba crossing to occur.
Following the criteria in Sec.~\ref{subsec:mpemba_def}, an ergotropic Mpemba crossing occurs if there exists a finite physical time $t^\ast > 0$ such that $\mathcal{W}_1(t^\ast) = \mathcal{W}_2(t^\ast)$, subject to the initial ordering $\mathcal{W}_1(0) > \mathcal{W}_2(0)$ and its persistent reversal for $t>t^\ast$.

For analytical convenience, we introduce the dimensionless time variable $s = e^{-\Gamma t}$. The physical time domain $t \in (0, \infty)$ is therefore mapped to $s \in (0, 1)$. The Mpemba crossing condition in Eq.~\eqref{eq:mpemba_crossing_time_def} is equivalent to
\begin{equation}
    r_1(s^\ast) - r_2(s^\ast) =(z_{2,0} - z_{1,0})s^\ast.
    \label{eq:total_crossing_basic}
\end{equation}
For nondegenerate initial population inversions ($z_{1,0} \neq z_{2,0}$), the candidate algebraic root is
\begin{equation}
    s^\ast = \frac{(C_{1,0}^2-C_{2,0}^2)\left((C_{1,0}^2-C_{2,0}^2)+4z_\infty(z_{1,0}-z_{2,0})\right)}{4(z_{1,0}-z_{2,0})\left(C_{2,0}^2(z_{1,0}-z_\infty)-C_{1,0}^2(z_{2,0}-z_\infty)\right)}.
    \label{eq:s_star_total}
\end{equation}
The detailed derivation is presented in Appendix~\ref{app:total_crossing_derivation}. Because Eq.~\eqref{eq:s_star_total} is obtained by repeated squaring, a candidate root with $0<s^\ast<1$ must also satisfy the original crossing equation~\eqref{eq:total_crossing_basic}.  When a physical crossing exists, its time is $t^\ast=-\ln s^\ast/\Gamma$. For pure initial states, the crossing time obtained from Eq.~\eqref{eq:s_star_total} reduces to the expression obtained in Ref.~\cite{sapui2026ergotropicmpemba}, whereas the present result applies to general mixed initial states. The crossing-time expression further shows that $t^\ast$ generally depends on the bath temperature through $z_\infty$. In contrast, the common ergotropy at the crossing,
\begin{equation}
    \mathcal{W}^\ast = \frac{\omega(C_{2,0}^2-C_{1,0}^2)}{4(z_{1,0}-z_{2,0})},
    \label{eq:ergotropy_at_crossing}
\end{equation}
depends only on the initial states and is temperature independent in this reference model.

In the long-time regime ($t \gg 1/\Gamma$), as $z(t) \to z_\infty < 0$, the battery enters the population-passive sector. Taylor expanding the Bloch radius $r(t)$ in Eq.~\eqref{eq:bloch_radius} for small $e^{-\Gamma t}$ yields
\begin{equation}
    r(t) = |z(t)| + \frac{C^2(t)}{2|z(t)|} + \mathcal O(e^{-2\Gamma t}).
    \label{eq:r_long_time_expansion}
\end{equation}
Because $z(t)<0$ and $z(t) = -|z(t)|$ in the long-time regime ($t \gg 1/\Gamma$) (as $z(t) \to z_\infty < 0$), the population inversion terms $z(t)$ cancel out, and the ergotropy becomes purely coherent, namely
\begin{equation}
    \mathcal{W}(t) \simeq \frac{\omega C_0^2}{4|z_\infty|}e^{-\Gamma t}.
    \label{eq:ergotropy_long_time}
\end{equation}
This result shows that the initial ergotropy is determined jointly by population inversion and coherence, whereas its asymptotic ordering near the common passive thermal state is controlled by the initial coherence. This change in ordering provides the physical basis for the persistent reversal. One might attribute this coherence-controlled asymptotic ordering to the slower decay of coherence relative to the population deviation in the GAD model. However, the extension with an additional pure-dephasing channel discussed in Appendix~\ref{app:pure_dephasing} demonstrates that a persistent ergotropic Mpemba crossing remains possible even when the two decay rates are equal.

\begin{figure}[t]
    \centering
    \includegraphics[width=\linewidth]{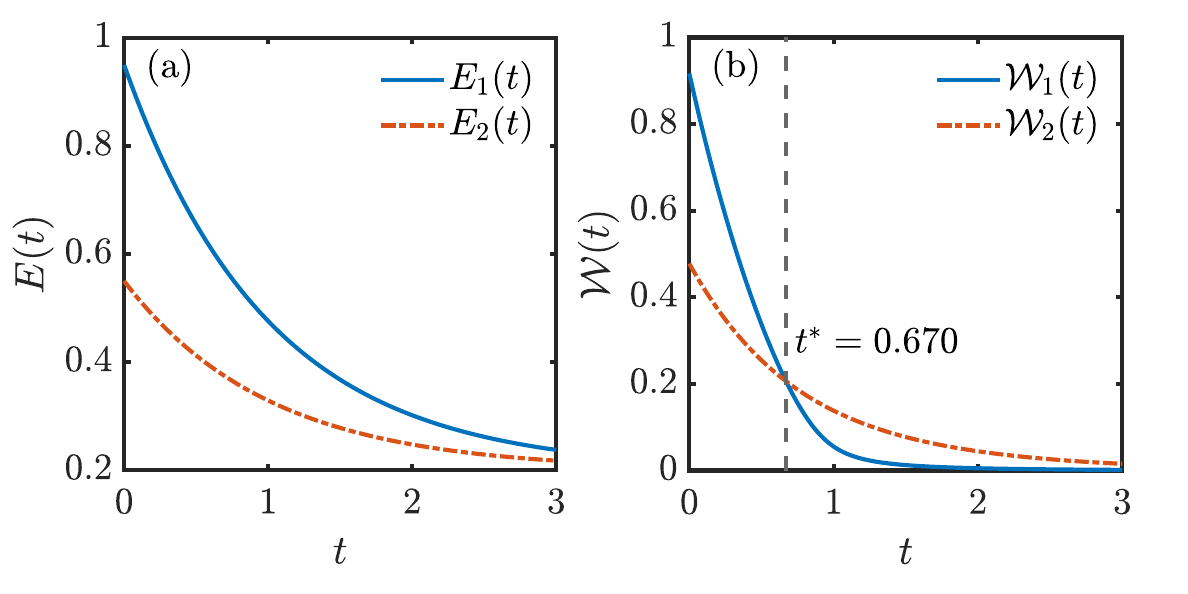}
    \caption{
    Stored energy and total ergotropy for the two initial states with $(z_{1,0},C_{1,0}) = (0.90, 0.25)$ and $(z_{2,0},C_{2,0}) = (0.10, 0.85)$, using $\omega=\Gamma=1$ and $z_\infty=-0.6$. 
    In panel (a), $E_1(t)>E_2(t)$ for all times, with no Mpemba crossing. 
    In panel (b), the total-ergotropy curves cross at $t^\ast\approx 0.670$, where $\mathcal W_1(t^\ast)=\mathcal W_2(t^\ast)\approx 0.2063$. 
    This illustrates an ergotropic Mpemba effect. 
    }
    \label{fig:energy_total_mpemba}
\end{figure}

To illustrate the ergotropic Mpemba effect, we consider two specific initial states parameterized by $(z_{1,0},C_{1,0}) = (0.90, 0.25)$ and $(z_{2,0},C_{2,0}) = (0.10, 0.85)$. State 1 is highly population-inverted, whereas State 2 is characterized by strong coherence. As depicted in Fig.~\ref{fig:energy_total_mpemba}(a), State 1 has a larger initial stored energy, $E_1(0) > E_2(0)$. Because the stored energy depends only on the population inversion $z(t)$, as shown in Eq.~\eqref{eq:stored_energy}, the sign of $\Delta E(t)$ remains unchanged for all $t > 0$, and no Mpemba crossing occurs.

In contrast, Fig.~\ref{fig:energy_total_mpemba}(b) shows the total ergotropy. At $t=0$, State 1 has a larger ergotropy ($\mathcal{W}_1(0) > \mathcal{W}_2(0)$) owing to its larger population inversion $z_{1,0}>z_{2,0}$. State 2 instead has the larger coherence. As both states approach the passive thermal state, the ergotropy ordering becomes coherence controlled and is consequently reversed. Substituting the parameters into Eq.~\eqref{eq:s_star_total} gives the physical root $s^\ast \approx 0.512$, corresponding to a crossing time $t^\ast \approx 0.670$. Beyond $t^\ast$, the ergotropy ordering is strictly reversed, whereas the stored energy satisfies $E_1(t)>E_2(t)$ throughout the entire evolution. These examples show that the quantum Mpemba effect is not an absolute property of the relaxation dynamics. Instead, it is a measure-dependent thermodynamic anomaly. In our case, the ergotropic Mpemba effect reflects the change from an initially population--coherence dependent ordering to a coherence-controlled asymptotic ordering.

Beyond the resource-based analysis above, Ref.~\cite{PhysRevLett.134.220402} proposed an intuitive thermodynamic explanation derived directly from the definition of ergotropy. This explanation suggests that the ergotropic Mpemba effect can originate from the disparate dynamical evolution of passive-state energies, with particular emphasis on the nonmonotonic evolution of the passive-state energy. In our model, we also investigated whether this thermodynamic perspective can fully elucidate the emergence of the total-ergotropy Mpemba effect. As detailed in Appendix~\ref{app:passive_monotonicity}, although our model can naturally exhibit nonmonotonic passive-state-energy evolution under specific initial conditions, we mathematically demonstrate that this nonmonotonicity is neither a sufficient nor a necessary condition for the ergotropic Mpemba effect to occur. 
Thus, passive-energy nonmonotonicity is a single-state dynamical property, whereas the ergotropic Mpemba effect is a pairwise ordering reversal between two trajectories. Consequently, relying solely on this thermodynamic measure cannot provide a universal and exact predictive framework for the ergotropic Mpemba effect studied here.

\subsection{Phase diagrams for the ergotropic Mpemba effect}
\label{subsec:phase_diagram}

The analytical expression for the crossing time $t^\ast$ implies that the ergotropic Mpemba effect does not universally occur for arbitrary pairs of initial states. To systematically identify the conditions for this anomaly, we fix State 2, with parameters $(z_{2,0}, C_{2,0})$ and initial dimensionless ergotropy $\mathcal{W}_2(0)$, obtained from Eq.~\eqref{eq:total_ergotropy_explicit} by measuring ergotropy in units of $\omega/2$, and scan the parameter space of State 1 $(z_{1,0}, C_{1,0})$. %

As implied by the long-time behavior in Eq.~\eqref{eq:ergotropy_long_time}, an ergotropic Mpemba crossing occurs when the initial ergotropy and coherence have opposite orderings,
\begin{align}
    \left(\mathcal{W}_1(0) - \mathcal{W}_2(0)\right)\left(C_{1,0} - C_{2,0}\right) < 0.
    \label{eq:total_mpemba_criterion}
\end{align}
This equation reproduces the criterion established in Ref.~\cite{sapui2026ergotropicmpemba}. Together with the uniqueness result proved in Appendix~\ref{app:total_crossing_derivation}, Eq.~\eqref{eq:total_mpemba_criterion} characterizes a single persistent finite-time reversal under the GAD dynamics. Notably, for fixed initial states, the occurrence criterion is independent of the common bath temperature, although the crossing time depends on temperature, as discussed above.
This condition naturally bifurcates into two distinct scenarios: Case 1, where $\mathcal{W}_1(0) > \mathcal{W}_2(0)$ and $C_{1,0} < C_{2,0}$; and Case 2, where $\mathcal{W}_1(0) < \mathcal{W}_2(0)$ and $C_{1,0} > C_{2,0}$. Since the analysis of the two scenarios is similar, we present the derivation for Case 1, from which the symmetric results for Case 2 can be directly inferred.

For Case 1, an ergotropic Mpemba crossing occurs if and only if the following two constraints are satisfied simultaneously.
\begin{enumerate}
    \item[(i)] \textit{Initial ergotropy advantage $\mathcal{W}_1(0) > \mathcal{W}_2(0)$:} State 1 must start with a higher ergotropy, establishing a parabolic lower bound for its initial coherence
    \begin{equation}
        C_{1,0}^2 > \mathcal{W}_2^2(0) - 2\mathcal{W}_2(0) z_{1,0}.
        \label{eq:ergotropy_boundary}
    \end{equation}
    \item[(ii)] \textit{Coherence advantage $C_{1,0} < C_{2,0}$:} State 2 must possess a larger initial coherence to ensure it eventually overtakes State 1 in the long-time limit, dictating the strict upper bound
    \begin{equation}
        C_{1,0} < C_{2,0}.
        \label{eq:coherence_boundary}
    \end{equation}
\end{enumerate}
In addition, the parameters of State 1 must represent a valid density matrix, subject to constraints that are independent of the above Mpemba-crossing conditions.

\begin{figure}[t]
    \centering
    \includegraphics[width=\linewidth]{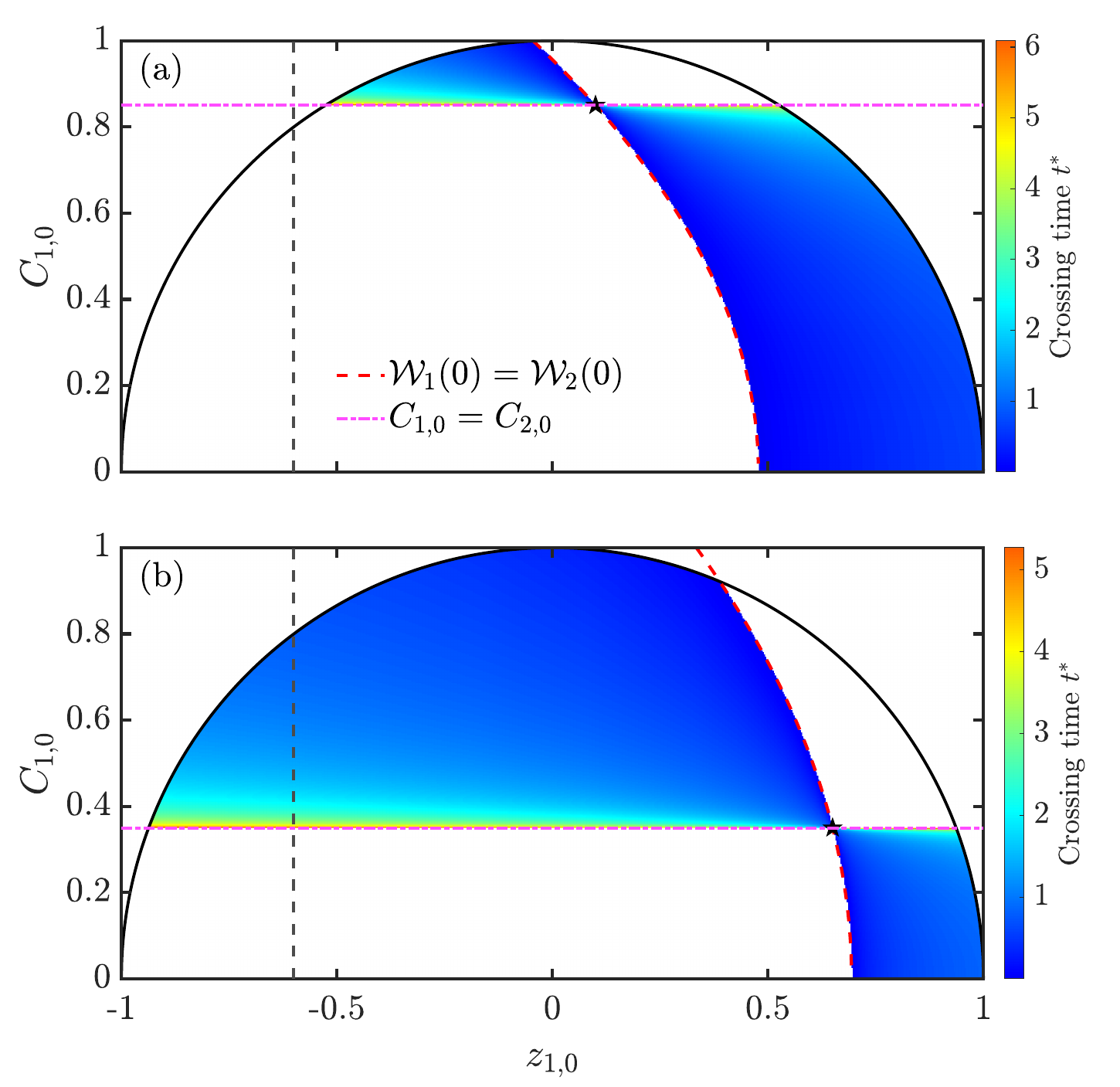}
    \caption{Phase diagram for the occurrence of the ergotropic Mpemba effect, with $\omega=\Gamma=1$ and $z_\infty=-0.6$. The shaded areas denote the numerically confirmed Mpemba-active regions, where a finite crossing time $0<t^\ast<\infty$ exists, with the color scale indicating the value of $t^\ast$. Two distinct reference states (State 2, marked by the black stars) are fixed at: (a) $(z_{2,0}, C_{2,0}) = (0.10, 0.85)$ and (b) $(z_{2,0}, C_{2,0}) = (0.65, 0.35)$. The red curves represent the analytical boundary $\mathcal{W}_1(0) = \mathcal{W}_2(0)$, while the magenta dash-dotted lines mark the boundary $C_{1,0} = C_{2,0}$. The black semicircles define the boundary of valid density matrices. The vertical gray dashed lines mark $z_{1,0}=z_\infty=-0.6$, separating reservoir-induced thermal charging ($z_{1,0}<z_\infty$) from self-discharging ($z_{1,0}>z_\infty$) for State 1.
    }
    \label{fig:phase_diagram}
\end{figure}

In Fig.~\ref{fig:phase_diagram}, we numerically plot the exact regions where the Mpemba effect occurs (i.e., where a finite crossing time $0 < t^\ast < \infty$ exists) for two distinct reference states: $(z_{2,0}, C_{2,0}) =(0.10, 0.85)$ in panel (a) and $(z_{2,0}, C_{2,0}) =(0.65, 0.35)$ in panel (b). The shaded areas denote these numerically confirmed Mpemba-active regions, with different colors indicating different crossing times. The agreement with the analytical boundaries confirms our analysis. Specifically, Case 1 corresponds to the lower-right region relative to the reference state (marked by a star), whereas Case 2 corresponds to the upper-left region. For self-discharging, $z_{j,0}>z_\infty$ ($j=1,2$) restricts these regions to the right of the gray dashed lines. This selects the physical sector without adding a crossing condition. 

Furthermore, these combined constraints allow us to extract strict bounds for one parameter of State 1 when the other is fixed. Taking Case 1 as an example: if we fix the initial population inversion within the range $\max\{z_{2,0}, \mathcal{W}_2(0) - 1\} < z_{1,0} < 1$, the occurrence of the Mpemba effect strictly bounds the initial coherence to
\begin{equation}
    \sqrt{\max\{0, \mathcal{W}_2^2(0) - 2\mathcal{W}_2(0) z_{1,0}\}}< C_{1,0} < \min\{C_{2,0}, \sqrt{1 - z_{1,0}^2}\}.
\end{equation}
Conversely, if we fix the initial coherence within $0 < C_{1,0} < C_{2,0}$, the initial population inversion is strictly bounded by
\begin{equation}
    \frac{\mathcal{W}_2^2(0) - C_{1,0}^2}{2\mathcal{W}_2(0)} < z_{1,0} < \sqrt{1 - C_{1,0}^2}.
\end{equation}
Corresponding bounds for Case 2 can be analogously derived.

\section{Resource-resolved ergotropy components}
\label{sec:ergotropy_decomposition}

As established in Sec.~\ref{sec:total_ergotropy_mpemba}, the total-ergotropy Mpemba crossing reflects the changing roles of population inversion and coherence in determining extractable work during relaxation. However, because $\mathcal W(t)$ depends nonlinearly on both $z(t)$ and $C(t)$, the separate thermodynamic roles of these microscopic resources cannot be inferred directly from their isolated dynamics. We therefore introduce a resource-resolved decomposition of ergotropy into an incoherent contribution $\mathcal W_{\rm inc}$ associated with population inversion and a coherent contribution $\mathcal W_{\rm coh}$ enabled by energy-basis coherence~\cite{PhysRevLett.129.130602,francica2020quantum,sapui2026ergotropicmpemba}. This decomposition translates microscopic resource competition into additive work components and provides the diagnostic basis for identifying how each component supports, suppresses, or reshapes the ergotropic Mpemba crossing.

In Sec.~\ref{subsec:decomposition}, we first define the coherent-incoherent decomposition of ergotropy and present closed-form expressions for $\mathcal W_{\rm inc}(t)$ and $\mathcal W_{\rm coh}(t)$ for the present qubit battery. In Sec.~\ref{subsec:coherent_anomalies}, we analyze the intrinsic relaxation behavior of the two components, showing that the incoherent ergotropy is order preserving and cannot display a Mpemba crossing, whereas the coherent ergotropy can exhibit both transient coherent-ergotropy crossings and Mpemba crossings in the passive sector. These results establish the theoretical basis used in Sec.~\ref{sec:dynamical_classification} to classify the ergotropic Mpemba crossing.

\subsection{Decomposition of ergotropy: Coherent and incoherent contributions}
\label{subsec:decomposition}

We first define $\mathcal D_{H_B}$ as the full dephasing map in the energy eigenbasis of $H_B$. For simplicity, we write $\mathcal D_{H_B}=\mathcal D$ in the following when no confusion can arise. For any state $\rho(t)$, this channel eliminates all off-diagonal terms in the $\{|g\rangle,|e\rangle\}$ basis, yielding the dephased state
\begin{equation}
    \mathcal D\left(\rho(t)\right) = \frac{1}{2}\left(\mathbb{I} + z(t)\sigma_z\right).
    \label{eq:dephased_state}
\end{equation}
The incoherent ergotropy $\mathcal{W}_{\rm inc}(t)$ is defined as the maximum work extractable from this dephased state via cyclic unitary operations, namely,
\begin{equation}
    \mathcal{W}_{\rm inc}(t)
    = \mathcal{W}\left(\mathcal D\left(\rho(t)\right)\right) = \Tr\left(\mathcal D\left(\rho(t)\right)H_B\right)
    - \Tr\left(\pi_{\mathcal D}(t)H_B\right),
    \label{eq:incoherent_ergotropy_def}
\end{equation}
where $\pi_{\mathcal D}(t)$ represents the passive state unitarily connected to $\mathcal D\left(\rho(t)\right)$. 

Since $\mathcal D\left(\rho(t)\right)$ is already diagonal in the energy basis, its extractable work is nonzero only when there is a positive population inversion, i.e., $z(t)>0$.
Consequently, the incoherent ergotropy can be written as the piecewise function
\begin{equation}
    \mathcal{W}_{\rm inc}(t) = 
    \begin{cases}
        \omega z(t), & z(t) > 0, \\[2mm]
        0, & z(t) \le 0,
    \end{cases}
    \label{eq:incoherent_ergotropy_piecewise}
\end{equation}
which can be recast in the compact form
\begin{equation}
    \mathcal{W}_{\rm inc}(t) = \frac{\omega}{2}\left(z(t) + |z(t)|\right).
    \label{eq:incoherent_ergotropy}
\end{equation}
Equation~\eqref{eq:incoherent_ergotropy} demonstrates that $\mathcal{W}_{\rm inc}(t)$ is governed exclusively by the population inversion $z(t)$ and therefore inherits the single decay rate $\Gamma$ in Eq.~\eqref{eq:z_solution}. The change of branch at $z(t)=0$ reflects the active-to-passive transition of the energy-dephased state, at which its population-only extractable work vanishes.

The coherent ergotropy $\mathcal{W}_{\rm coh}(t)$ represents the extractable work enabled by the quantum coherence resource. It is defined as the direct difference between the total ergotropy and its incoherent counterpart
\begin{equation}
    \mathcal{W}_{\rm coh}(t) = \mathcal{W}(t) - \mathcal{W}_{\rm inc}(t).
    \label{eq:coherent_ergotropy_def}
\end{equation}
Substituting the explicit expressions for the total ergotropy in Eq.~\eqref{eq:total_ergotropy_explicit} and the incoherent ergotropy in Eq.~\eqref{eq:incoherent_ergotropy} into Eq.~\eqref{eq:coherent_ergotropy_def} gives
\begin{equation}
    \mathcal{W}_{\rm coh}(t) = \frac{\omega}{2}\left(r(t) - |z(t)|\right),
    \label{eq:coherent_ergotropy}
\end{equation}
or, explicitly in terms of the population inversion $z(t)$ and coherence $C(t)$,
\begin{equation}
    \mathcal{W}_{\rm coh}(t) = \frac{\omega}{2}\left(\sqrt{z^2(t) + C^2(t)} - |z(t)|\right).
    \label{eq:coherent_ergotropy_explicit}
\end{equation}
Note that the coherence $C(t)$ decays exponentially, as shown in Eq.~\eqref{eq:C_solution}. Therefore, for any finite time $t$, $\mathcal{W}_{\rm coh}(t) = 0$ if and only if the state has zero initial coherence ($C_0 = 0$). For any physical state with nonvanishing coherence ($C_0 \neq 0$), it remains strictly positive and vanishes only asymptotically in the long-time limit as $t \to \infty$. 

Crucially, the decomposition of ergotropy highlights a dynamical asymmetry. In contrast to the strictly monotonic behavior of \(\mathcal{W}_{\rm inc}(t)\), the coherent ergotropy couples both the population and coherence modes nonlinearly. In particular, the absolute value term \(|z(t)|\) in Eq.~\eqref{eq:coherent_ergotropy_explicit} dynamically modulates the extractable coherent work.

\subsection{\texorpdfstring{Transient and Mpemba crossings of coherent ergotropy}{Transient and Mpemba crossings of coherent ergotropy}}
\label{subsec:coherent_anomalies}

\begin{figure}[t]
    \centering
    \includegraphics[width=\linewidth]{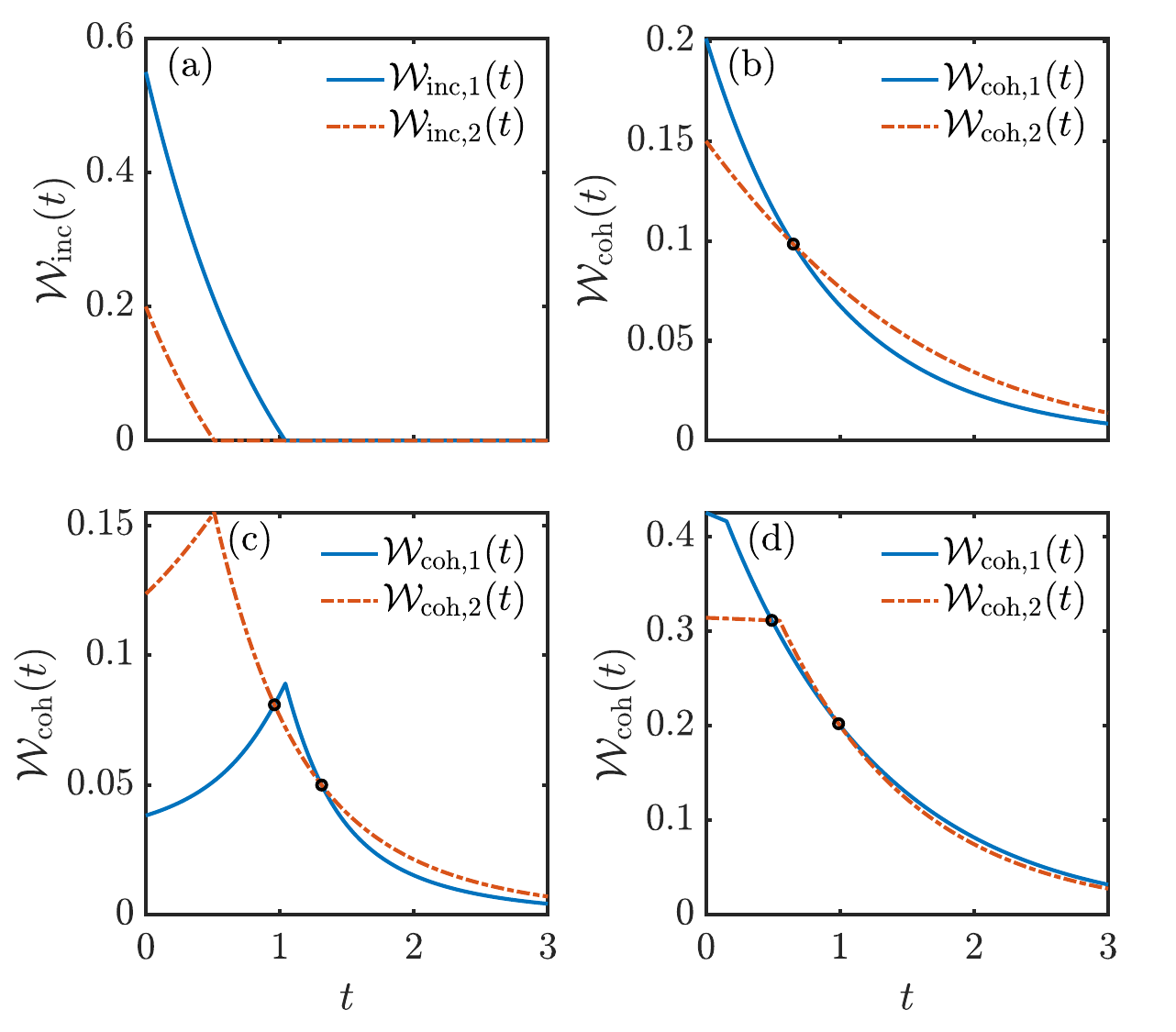}
    \caption{Dynamical behavior of the incoherent and coherent ergotropy components with $\omega = \Gamma = 1$ and $z_\infty = -0.3$. All crossing points are marked by black circles. 
    (a) The incoherent ergotropy $\mathcal{W}_{\text{inc}}(t)$ for active initial states $(z_{1,0}, C_{1,0}) = (0.55, 0.3)$ and $(z_{2,0}, C_{2,0}) = (0.2, 0.4)$. 
    (b) The coherent ergotropy $\mathcal{W}_{\text{coh}}(t)$ for passive initial states $(z_{1,0}, C_{1,0}) = (-0.05, 0.45)$ and $(z_{2,0}, C_{2,0}) = (-0.45, 0.6)$. 
    (c) The coherent ergotropy $\mathcal{W}_{\text{coh}}(t)$ for the same active initial states as in (a). 
    (d) The coherent ergotropy $\mathcal{W}_{\text{coh}}(t)$ for the active initial states $(z_{1,0}, C_{1,0}) = (0.05, 0.9)$ and $(z_{2,0}, C_{2,0}) = (0.22, 0.82)$, where the coherent ergotropy decays monotonically. 
    }
    \label{fig:coherent_ergotropy_comparison}
\end{figure}

Next, we consider whether the Mpemba effect exists for the incoherent and coherent ergotropy components. As shown in Eq.~\eqref{eq:incoherent_ergotropy}, the incoherent ergotropy is strictly tied to the population inversion $z(t)$. Because any two distinct initial states relax to the same thermal fixed point $z_\infty$ at the same rate $\Gamma$, their trajectories $z_j(t)$ can never intersect at any finite time. As depicted in Fig.~\ref{fig:coherent_ergotropy_comparison}(a), the incoherent ergotropy curves maintain a strict, order-preserving decay. This rigorously precludes any incoherent ergotropic Mpemba effect.

In contrast, the coherent ergotropy $\mathcal{W}_{\rm coh}(t)$ exhibits a richer dynamical landscape. In the passive regime with $z_{1,0}, z_{2,0} \le 0$, the incoherent ergotropy components of both states, denoted by $\mathcal W_{\text{inc},j}$ with $j=1,2$, vanish. Therefore, the coherent ergotropy $\mathcal{W}_{\rm coh}(t)$ coincides with the total ergotropy and shares the same crossing times and occurrence conditions. As shown in Fig.~\ref{fig:coherent_ergotropy_comparison}(b), the absence of active population inversion allows the coherent ergotropy to decay smoothly and monotonically. The single intersection observed here is a Mpemba crossing driven purely by coherent ergotropy. 

For initially active states with positive population inversion ($z_0 > 0$), the ergotropy dynamics is determined jointly by the incoherent and coherent ergotropy components. As an active battery self-discharges toward a thermal bath ($z_\infty < 0$), it must traverse the zero-inversion point. This active-to-passive transition reconfigures the ergotropy: a positive population inversion not only gives a nonvanishing incoherent ergotropy but also strongly suppresses the coherent ergotropy. For $z(t)>0$, Eq.~\eqref{eq:coherent_ergotropy_explicit} can be written as
\begin{align}
    \mathcal{W}_{\rm coh}(t) = \frac{\omega}{2} \frac{C^2(t)}{\sqrt{z^2(t)+C^2(t)} + z(t)}.
\end{align}
Because $\mathcal{W}_{\rm coh}(t)$ depends nonlinearly on both $C(t)$ and the instantaneous population imbalance $z(t)$, monotonic coherence decay need not imply monotonic coherent ergotropy. See Fig.~\ref{fig:coherent_ergotropy_comparison}(c).

Because population inversion suppresses coherent ergotropy, a highly inverted active state ($z_{1,0}>z_{2,0}$) experiences stronger suppression of its coherent ergotropy. The first crossing in Fig.~\ref{fig:coherent_ergotropy_comparison}(c) reflects this population-induced suppression. This transient coherent-ergotropy crossing represents a temporary reversal in the additional extractable work enabled by coherence, rather than a reversal of the underlying coherence resource itself. Since this reversal does not persist, it does not satisfy the Mpemba-crossing criterion in Sec.~\ref{subsec:mpemba_def}. Once both states enter the passive sector, their subsequent intersection coincides with the Mpemba crossing of the total ergotropy. 

One might naturally ask whether enforcing the monotonicity of the coherent ergotropy would eliminate the transient coherent-ergotropy crossing. To address this, we derive the strict monotonicity condition for the coherent ergotropy, $d\mathcal{W}_{\text{coh}}/dt < 0$, for $z_{0}>0$
\begin{align}
    C_0^2 + 4z_\infty(z_0 - z_{\infty}) > 0.
\end{align}
As illustrated in Fig.~\ref{fig:coherent_ergotropy_comparison}(d), even when $\mathcal{W}_{\rm coh}(t)$ decays monotonically, it can still display a transient coherent-ergotropy crossing before the subsequent Mpemba crossing of the total ergotropy.

To examine whether these early intersections are merely artifacts of the nonsmooth branch at $z=0$, we introduce a smooth regularization solely as a robustness diagnostic,
\begin{equation}
\mathcal W_{\rm coh}^{(\epsilon)}(t)=\frac{\omega}{2}\left(\sqrt{z^2(t)+C^2(t)+\epsilon^2}-\sqrt{z^2(t)+\epsilon^2}\right),
\end{equation}
with $\epsilon>0$. The regularization is smooth at $z=0$,nonnegative and vanishes for $C(t)=0$, and approaches the standard coherent ergotropy as $\epsilon\to0^+$. Using the parameters of Figs.~\ref{fig:coherent_ergotropy_comparison}(c) and \ref{fig:coherent_ergotropy_comparison}(d), the early crossings persist at $t\simeq0.96294$ and $0.49506$, respectively, for $\epsilon=0.01$, compared with $t\simeq0.95953$ and $0.49097$ without regularization. Thus, these transient crossings are robust against a small smoothing of the branch point and are not caused solely by the kink in $|z|$.

These transient coherent-ergotropy crossings highlight the distinction between the underlying coherence resource and its thermodynamic work value. Specifically, $C(t)$ quantifies the amount of energy-basis coherence, whereas $\mathcal{W}_{\rm coh}(t)$ measures the additional extractable work enabled by coherence for the instantaneous population configuration~\cite{Wang_2026,PhysRevLett.129.130602,francica2020quantum}. Thus, although the coherence ordering of two states is preserved under GAD dynamics, their coherent-ergotropy ordering can be temporarily reversed because of the population dependence of $\mathcal{W}_{\rm coh}(t)$.

The analysis in this section clarifies how the underlying resources contribute to ergotropy. The incoherent ergotropy cannot generate a Mpemba crossing, whereas the coherent ergotropy can exhibit Mpemba crossings as well as transient coherent-ergotropy crossings. Therefore, distinct mechanisms can underlie Mpemba crossings of the total ergotropy. Based on whether the batteries are in the active or passive sector (with positive or negative population inversion), we present a detailed classification of the different mechanisms of ergotropic Mpemba crossings in the next section.

\section{Dynamical classifications of ergotropic Mpemba crossings}
\label{sec:dynamical_classification}

The coherent-incoherent decomposition developed in Sec.~\ref{sec:ergotropy_decomposition} shows that the active-to-passive transition of population inversion qualitatively changes the relaxation dynamics of ergotropy. We use these transitions to partition the self-discharging dynamics into distinct temporal regimes. Within each regime, we evaluate the reversal contributions at the Mpemba crossing time $t^\ast$, thereby identifying whether coherent or incoherent ergotropy drives or suppresses the total ergotropic Mpemba crossing.

In Sec.~\ref{subsec:formulation}, we introduce the reversal rates of the incoherent and coherent ergotropy, define the normalized positive driving ratios, and summarize the three dynamical regimes in Table~\ref{tab:dynamical_regimes}. In Secs.~\ref{subsubsec:regime_I}--\ref{subsec:regime_III}, we analyze the early active--active, mixed active--passive, and late passive--passive crossings, respectively, and determine the dominant positive driving component in each regime.

\subsection{Reversal rate and \texorpdfstring{positive driving ratios}{positive driving ratios}}
\label{subsec:formulation}

We now quantify how the coherent and incoherent ergotropy components contribute to the total ergotropic Mpemba crossing.
Without loss of generality, we first focus on the lower-right Mpemba-active region (Case~1) established in Fig.~\ref{fig:phase_diagram}, where $\mathcal{W}_1(0) > \mathcal{W}_2(0)$ and $C_{1,0} < C_{2,0}$. This configuration implies that State 1 has a larger initial population inversion ($z_{1,0} > z_{2,0}$). For clarity, we assume $z_{2,0}>0$, which gives the complete analysis structure. The initially passive case $z_{2,0}<0$ reduces to a simpler limit without changing the conclusions.

Using the dimensionless time variable $s = e^{-\Gamma t}$, Eq.~\eqref{eq:z_solution} gives the transition point from the active ($z(t)>0$) to the passive ($z(t)<0$) sector as
\begin{equation}
\label{eq:zero-inversion_time_s}
s_{z,j} =  \frac{z_\infty}{z_\infty - z_{j,0}},
\end{equation}
with $j=1,2$. The corresponding physical time is denoted by $t_{z,j}$. For initially active states, $t_{z,j}=-\ln s_{z,j}/\Gamma$ also depends on the bath temperature through $z_\infty$ in Eq.~\eqref{eq:zero-inversion_time_s}. Because State 1 has the larger initial population inversion, it reaches the passive sector later than State 2, establishing the ordering $t_{z,1} > t_{z,2}$. We can therefore partition the dynamics according to the chronological ordering of the exact crossing time $t^\ast$ relative to the zero-inversion boundaries $t_{z,1}$ and $t_{z,2}$. This natural alignment with the previously identified turning points divides the Mpemba-active parameter space into three distinct temporal regimes, as summarized in Table~\ref{tab:dynamical_regimes}. Further details on the three regimes are given in the following subsections.

To quantify how each ergotropy component contributes to the reversal of the total ergotropy ordering, we evaluate its instantaneous behavior at the Mpemba crossing time $t^\ast$. The Mpemba crossing occurs when the ergotropy difference $\Delta\mathcal W(t)$ decreases through zero. Accordingly, we define the positive total reversal rate at the crossing time as
\begin{equation}
\label{eq:reversal_rate}
D_{\text{tot}} = -\left.\frac{d}{dt} \Delta \mathcal{W}(t)\right|_{t=t^\ast} > 0.
\end{equation}
Employing the coherent-incoherent decomposition, the total reversal rate can be decomposed as $D_{\text{tot}} = D_{\text{inc}} + D_{\text{coh}}$, where $D_{\text{inc}}$ and $D_{\text{coh}}$ are the incoherent and coherent reversal contributions, respectively. Specifically, we have
\begin{equation}
\label{eq:D_decompositions}
D_{\alpha} = -\left. \frac{d}{dt} \big( \mathcal{W}_{\alpha,1}(t) - \mathcal{W}_{\alpha,2}(t) \big) \right|_{t=t^\ast},
\end{equation}
with $\alpha \in \{\text{inc}, \text{coh}\}$.  Physically, a positive contribution $D_{\alpha} > 0$ indicates that the corresponding component actively drives the Mpemba crossing, whereas a negative value $D_{\alpha} < 0$ implies suppression of the reversal. By applying the explicit ergotropy definitions, we obtain the general analytical expressions for the reversal rates
\begin{subequations}
\begin{gather} \label{eq:D_inc_expr}
    D_{\text{inc}} = \omega \Gamma s^\ast \big( A_1 \Theta\left( z_1(s^\ast) \right) - A_2 \Theta\left( z_2(s^\ast) \right) \big),\\
    D_{\text{coh}} = \frac{\omega \Gamma s^\ast}{2} \mathcal{K}^\ast, \label{eq:D_coh_expr}
\end{gather}
\end{subequations}
where $A_j = z_{j,0} - z_\infty$ represents the initial relaxation amplitude of the population inversion, and 
$\mathcal{K}^\ast = K_1^\ast - K_2^\ast$, with the auxiliary kinematic factor $K_j^\ast$ defined by
\begin{equation}
    K_j^\ast = \frac{A_j z_j(s^\ast) + C_{j,0}^2/2}{r_j(s^\ast)} - A_j \text{sgn}\left( z_j(s^\ast) \right). \label{eq:K_factor}
\end{equation}
Here, $\Theta\left(\cdot\right)$ is the Heaviside step function and $\text{sgn}\left(\cdot\right)$ is the sign function, with $\text{sgn}\left(0\right)=0$. The presence of the piecewise functions mathematically formalizes the active-to-passive transitions discussed in Sec.~\ref{sec:ergotropy_decomposition}.

\begin{table*}[t]
    \caption{Dynamical classifications and positive driving ratios of the three regimes for the total ergotropic Mpemba crossing in the Case~1 configuration with $\mathcal{W}_1(0)>\mathcal{W}_2(0)$ and $C_{1,0}<C_{2,0}$. Here $z_j(t^\ast)$ ($j=1,2$) is the population inversion of State $j$ evaluated at the physical Mpemba crossing time $t^\ast$. Its sign identifies whether the state is active ($z_j>0$) or passive ($z_j<0$). The physical zero-inversion time $t_{z,j}$ is related to the dimensionless point $s_{z,j}=e^{-\Gamma t_{z,j}}$ given by Eq.~\eqref{eq:zero-inversion_time_s}. The final column lists the possible values of the positive driving ratios defined in Eq.~\eqref{eq:eta}.}
    \label{tab:dynamical_regimes}
    \begingroup
    \setlength{\tabcolsep}{4pt}
    \renewcommand{\arraystretch}{1.3}
    \begin{tabular}{@{}ccccc@{}}
        \hline\hline
        \begin{minipage}[t]{0.04\textwidth}\end{minipage} &
        \begin{minipage}[t]{0.16\textwidth}\textbf{Regime}\end{minipage} &
        \begin{minipage}[t]{0.25\textwidth}\textbf{Population inversion}\end{minipage} &
        \begin{minipage}[t]{0.22\textwidth}\textbf{Crossing time}\end{minipage} &
        \begin{minipage}[t]{0.26\textwidth}\textbf{Positive driving ratios}\end{minipage} \\
        \hline
        \begin{minipage}[t]{0.04\textwidth}I\end{minipage} &
        \begin{minipage}[t]{0.16\textwidth}active--active\end{minipage} &
        \begin{minipage}[t]{0.25\textwidth}$z_1(t^\ast)>0,\quad z_2(t^\ast)>0$\end{minipage} &
        \begin{minipage}[t]{0.22\textwidth}$t^\ast<t_{z,2}<t_{z,1}$\end{minipage} &
        \begin{minipage}[t]{0.26\textwidth}$0<\eta_{\text{inc}}^{\text{I}}\le1,\quad 0\le\eta_{\text{coh}}^{\text{I}}<1$\end{minipage} \\[0.7em]
        \begin{minipage}[t]{0.04\textwidth}II\end{minipage} &
        \begin{minipage}[t]{0.16\textwidth}active--passive\end{minipage} &
        \begin{minipage}[t]{0.25\textwidth}$z_1(t^\ast)>0,\quad z_2(t^\ast)<0$\end{minipage} &
        \begin{minipage}[t]{0.22\textwidth}$t_{z,2}<t^\ast<t_{z,1}$\end{minipage} &
        \begin{minipage}[t]{0.26\textwidth}$\eta_{\text{inc}}^{\text{II}}=1,\quad \eta_{\text{coh}}^{\text{II}}=0$\end{minipage} \\[0.7em]
        \begin{minipage}[t]{0.04\textwidth}III\end{minipage} &
        \begin{minipage}[t]{0.16\textwidth}passive--passive\end{minipage} &
        \begin{minipage}[t]{0.25\textwidth}$z_1(t^\ast)<0,\quad z_2(t^\ast)<0$\end{minipage} &
        \begin{minipage}[t]{0.22\textwidth}$t^\ast>t_{z,1}>t_{z,2}$\end{minipage} &
        \begin{minipage}[t]{0.26\textwidth}$\eta_{\text{inc}}^{\text{III}}=0,\quad \eta_{\text{coh}}^{\text{III}}=1$\end{minipage} \\
        \hline\hline
    \end{tabular}
    \endgroup
\end{table*}

To illustrate the mechanism of the ergotropic Mpemba effect more clearly, we filter out suppressive contributions and evaluate the normalized positive weights. We thus define the normalized positive driving ratios as
\begin{equation}\label{eq:eta}
    \eta_{\alpha} = \frac{\max\{0, D_{\alpha}\}}{\max\{0, D_{\text{inc}}\} + \max\{0, D_{\text{coh}}\}},
\end{equation}
with $\alpha \in \{\text{inc}, \text{coh}\}$. The denominator is strictly positive: otherwise, $D_{\text{inc}},D_{\text{coh}}\leq0$ would imply $D_{\text{tot}}=D_{\text{inc}}+D_{\text{coh}}\leq0$, contradicting $D_{\text{tot}}>0$ at a Mpemba crossing. Thus, \(\eta_\alpha\) measures the relative weight of component \(\alpha\) among the positive local driving contributions, while suppressive contributions remain encoded in the sign of \(D_\alpha\). By construction, $\eta_{\text{inc}}+\eta_{\text{coh}}=1$, and we say that a thermodynamic component provides the dominant positive contribution to the ergotropic Mpemba effect at the crossing if its positive driving ratio satisfies $\eta_\alpha>1/2$. In the following subsections, we apply this diagnostic quantity to analyze the mechanism of ergotropic Mpemba crossings in the three dynamical regimes.

\subsection{Regime I: Early active--active crossing}
\label{subsubsec:regime_I}

Regime I is defined by $t^\ast < t_{z,2} < t_{z,1}$ (i.e., $s^\ast > s_{z,2} > s_{z,1}$), which represents an early-time crossing. In this time regime, both states remain in the active sector, possessing positive population inversions and nonvanishing incoherent ergotropy. By substituting the general crossing root $s^\ast$ into $s^\ast > s_{z,2} > s_{z,1}$, we obtain the condition for the crossing to lie in Regime I
\begin{equation}
    (\Delta C)^2 A_2 > -4 C_{2,0}^2 z_\infty (\Delta z_0)^2,
\end{equation}
where $\Delta z_0 = z_{1,0} - z_{2,0} > 0$, $\Delta C = C_{2,0}^2 - C_{1,0}^2 > 0$, and $A_j = z_{j,0} - z_\infty$.

To reveal the underlying mechanism driving the reversal in Regime I, we evaluate the reversal rates defined in Eq.~\eqref{eq:D_decompositions}. We find that the incoherent reversal contribution is strictly positive
\begin{equation}
    D_{\text{inc}}^{\text{I}} = \omega \Gamma s^\ast \Delta z_0 > 0.
\end{equation}
This demonstrates that in Regime I, the decay of the incoherent ergotropy always provides a positive contribution to the ergotropic Mpemba crossing. Conversely, the coherent reversal rate $D_{\text{coh}}^{\text{I}}$ given by Eq.~\eqref{eq:D_coh_expr} does not have a fixed sign. Depending on the specific parameters, coherent ergotropy may actively drive the crossing ($\mathcal{K}^\text{I} > 0$) or suppress it ($\mathcal{K}^\text{I} < 0$).

Substituting these component rates into the normalized positive driving ratio $\eta_\alpha$ defined in Eq.~\eqref{eq:eta}, we obtain
\begin{subequations}
\begin{align}
&\eta_{\text{inc}}^{\text{I}} = \frac{2\Delta z_0}{2\Delta z_0 + \max\left\{0, \mathcal{K}^\text{I}\right\}}, \\
&\eta_{\text{coh}}^{\text{I}} = \frac{\max\left\{0, \mathcal{K}^\text{I}\right\}}{2\Delta z_0 + \max\left\{0, \mathcal{K}^\text{I}\right\}}.
\end{align}
\end{subequations}
These expressions show that for \(\mathcal{K}^{\rm I}<0\), coherent ergotropy suppresses the reversal and incoherent ergotropy is the only positive driver. For \(0<\mathcal{K}^{\rm I}<2\Delta z_0\), both components drive the crossing, with the incoherent contribution being larger, while they contribute equally at \(\mathcal{K}^{\rm I}=2\Delta z_0\). For \(\mathcal{K}^{\rm I}>2\Delta z_0\), the coherent contribution becomes the dominant positive driver.

\begin{figure}[t]
    \centering
    \includegraphics[width=\linewidth,trim=0 0 45 5,clip]{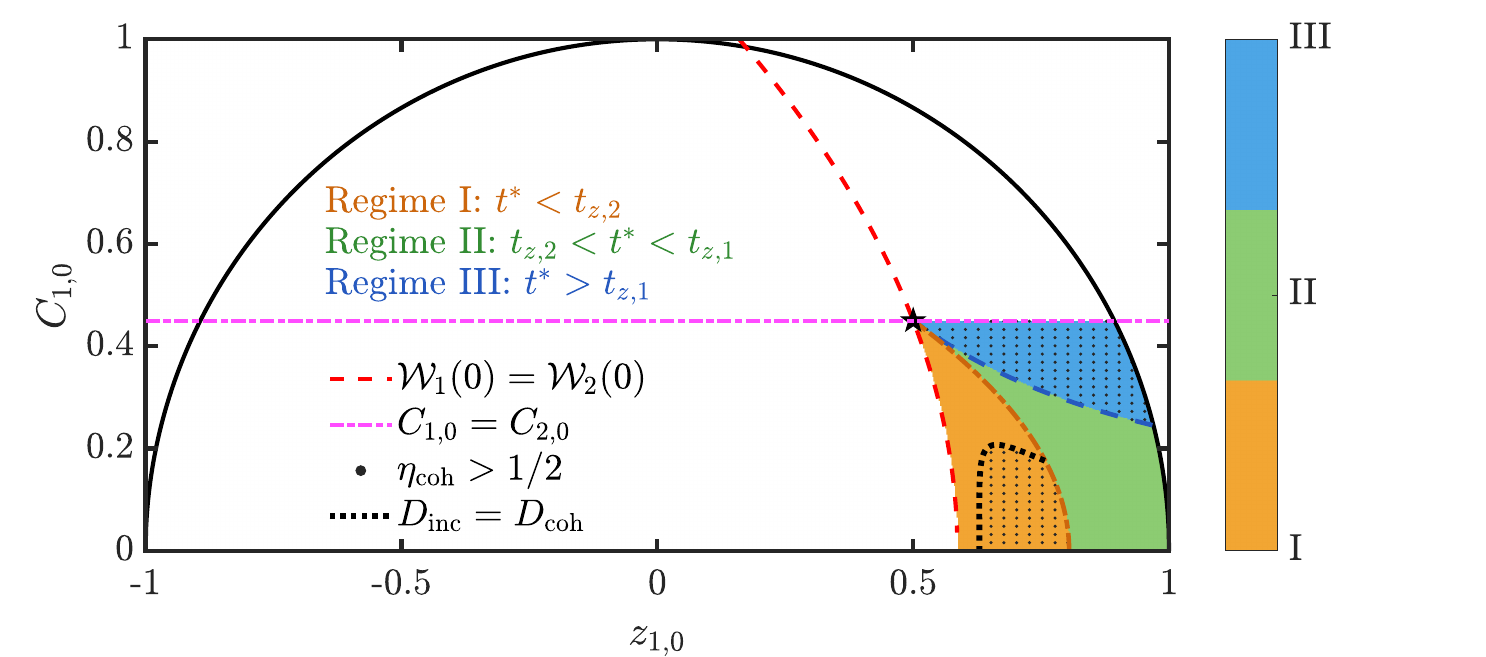} 
    \caption{Dynamical phase diagram of the ergotropic Mpemba effect, with $\omega=\Gamma=1$ and $z_\infty=-0.6$. The reference state is fixed at $(z_{2,0}, C_{2,0}) = (0.50, 0.45)$. We focus on the representative Case~1 region with $W_1(0) > W_2(0)$ and $C_{1,0} < C_{2,0}$. The parameter space of $(z_{1,0},C_{1,0})$ is partitioned into three regimes: Regime I (orange, active--active crossing), Regime II (green, mixed active--passive crossing), and Regime III (blue, passive--passive crossing). The black-dotted region marks the parameter subspace where coherent ergotropy is the dominant positive driving component, with positive driving ratio $\eta_{\text{coh}} > 1/2$. The black dashed line marks the boundary ($\eta_{\text{coh}} = \eta_{\text{inc}}$) within Regime I. 
    }
    \label{fig:dominant_phase_diagram}
\end{figure}

Figure~\ref{fig:dominant_phase_diagram} illustrates Regime I together with the positive driving ratios. The boundary $\mathcal{K}^\text{I} = 2 \Delta z_0$, marked by the black dashed line, separates Regime I into regions with different dominant positive driving components. The regions with and without black dots correspond to $\eta_{\text{coh}}>1/2$ and $\eta_{\text{inc}}>1/2$, respectively. These results show that Regime I has no universally dominant positive driving component and its mechanism is parameter-dependent and must be determined by evaluating the reversal rates.

\subsection{Regime II: Mixed active--passive crossing}
\label{subsec:regime_II}

Regime II describes a mixed active--passive crossing in which State 1 remains population-inverted whereas State 2 is already passive at the Mpemba crossing. It is characterized by $t_{z,2} < t^\ast < t_{z,1}$. Accordingly, the algebraic constraints for this regime are
\begin{subequations}
\begin{align}
    &(\Delta C)^2 A_1 > -4 C_{1,0}^2 z_\infty (\Delta z_0)^2,\\
    &(\Delta C)^2 A_2 < -4 C_{2,0}^2 z_\infty (\Delta z_0)^2.
\end{align}
\end{subequations}
Since State 2 has vanishing incoherent ergotropy in Regime II, the incoherent reversal rate $D_\text{inc}$ given by Eq.~\eqref{eq:D_decompositions} is strictly positive, namely
\begin{equation}
    D_{\text{inc}}^{\text{II}} = \omega \Gamma s^\ast A_1 > 0.
\end{equation}
In other words, the decay of State 1's population inversion drives the total ergotropy reversal. Conversely, as derived in Appendix~\ref{app:derivation_of_domain}, the kinematic factor $\mathcal{K}^{\text{II}}$ in this regime is unconditionally negative. Consequently, the coherent reversal rate is strictly negative ($D_{\text{coh}}^{\text{II}} < 0$), revealing that coherent ergotropy suppresses the ergotropic Mpemba crossing.

According to Eq.~\eqref{eq:eta}, we find that the normalized positive driving ratios in Regime II satisfy
\begin{equation}
    \eta_{\text{inc}}^{\text{II}} = 1, \quad \eta_{\text{coh}}^{\text{II}} = 0.
    \label{eq:eta_regime_II}
\end{equation}
Equation~\eqref{eq:eta_regime_II} therefore means that incoherent ergotropy is the only positive local driver in Regime II. However, that does not imply that the coherent component is dynamically irrelevant. Since \(D_{\rm coh}^{\rm II}<0\), the coherent ergotropy suppresses the reversal, and $D_{\rm inc}^{\rm II}>D_{\rm tot}.$ Thus, part of the positive incoherent contribution compensates the coherent suppression, while the remainder produces the Mpemba crossing. Numerical examples are shown in Fig.~\ref{fig:dominant_phase_diagram}.

\subsection{Regime III: Late passive--passive crossing}
\label{subsec:regime_III}

The remaining Regime III is defined by $t^\ast > t_{z,1} > t_{z,2}$. In this case, the ergotropic Mpemba crossing occurs after both states have developed negative population inversions and hence have vanishing incoherent ergotropy. The corresponding algebraic constraint for Regime III is
\begin{equation}
    (\Delta C)^2 A_1 < -4 C_{1,0}^2 z_\infty (\Delta z_0)^2.
\end{equation}
Consequently, the total ergotropy at the crossing is entirely coherent, namely $\mathcal{W}(t^\ast) = \mathcal{W}_{\text{coh}}(t^\ast)$. Therefore, the incoherent reversal rate evaluates exactly to zero, $D_{\text{inc}}^{\text{III}} = 0$. The incoherent ergotropy thus provides no contribution to the Mpemba crossing.

Furthermore, as demonstrated in Appendix~\ref{app:derivation_of_domain}, the kinematic factor $\mathcal{K}^{\text{III}}$ for this regime is strictly positive. This yields a strictly positive coherent reversal rate
\begin{equation}
    D_{\text{coh}}^{\text{III}} = \frac{\omega \Gamma s^\ast}{2} \mathcal{K}^{\text{III}} > 0,
\end{equation}
confirming that coherent ergotropy drives the Mpemba crossing. Correspondingly, the normalized positive driving ratios are
\begin{equation}
    \eta_{\text{inc}}^{\text{III}} = 0, \quad \eta_{\text{coh}}^{\text{III}} = 1.
\end{equation}
Thus, coherent ergotropy is the sole positive driving component in Regime III. Numerical examples are shown in Fig.~\ref{fig:dominant_phase_diagram}.

\section{Conclusion and Outlook}
\label{sec:conclusion}

In conclusion, we have systematically investigated the Mpemba effect in a self-discharging qubit quantum battery. We showed that the stored energy does not exhibit a Mpemba crossing under the generalized amplitude-damping dynamics, whereas the total ergotropy can display a finite-time Mpemba reversal. For the total ergotropy, we recovered the established occurrence criterion~\cite{sapui2026ergotropicmpemba} and derived the exact crossing time for general mixed initial states. The reversal reflects the change from an initially population--coherence-dependent ergotropy ordering to a coherence-controlled asymptotic ordering.

We further resolved the mechanism of this effect by decomposing ergotropy into incoherent and coherent contributions. The incoherent ergotropy, which is directly tied to population inversion, was shown to be order preserving and therefore cannot independently generate a Mpemba crossing. By contrast, the coherent ergotropy can exhibit crossings through different mechanisms, depending on whether the states are in the active or passive sector. Building on this decomposition, we classified the total ergotropic Mpemba effect into distinct dynamical regimes and quantified the positive driving ratios of the incoherent and coherent components. This analysis reveals that the total ergotropic Mpemba effect is produced by the competition between population-related and coherence-related work contributions, with the dominant positive driving component depending on the parameter region.

Our results highlight the resource-dependent nature of Mpemba physics in quantum batteries. The framework developed here combines the microscopic dynamics of population inversion and coherence with the coherent-incoherent decomposition of ergotropy, providing a systematic route to identify the mechanisms of anomalous relaxation in quantum batteries. The quantities entering this framework are experimentally accessible in current single-qubit platforms, with coherent and incoherent ergotropies measured in a single-spin system~\cite{PhysRevLett.133.180401} and quantum Mpemba dynamics demonstrated in trapped-ion experiments~\cite{PhysRevLett.133.010402,PhysRevLett.133.010403}. For the present classification, the three dynamical regimes can then be distinguished simply by the signs of \(z_j(t^*)\). Beyond the present single-qubit setting, the same resource-resolved framework can be extended to many-body quantum batteries, where collective population modes, coherence, correlations, and entanglement may jointly shape the self-discharging dynamics.

\begin{acknowledgments}
This work was supported by the NSFC (Grants No. 12275215, No. 12305028, and No. 12247103), Scientific Research Program Funded by Education Department of Shaanxi Provincial Government (Program No.24JP186 and No.25JP183), and the Youth Innovation Team of Shaanxi Universities. KZ is supported by the China Postdoctoral Science Foundation under Grant No. 2025M773421, Shaanxi Province Postdoctoral Science Foundation under Grant No. 2025BSHYDZZ017.
\end{acknowledgments}

\begin{appendix}
\setcounter{figure}{4}
\setcounter{table}{1}
\renewcommand{\thefigure}{\arabic{figure}}
\renewcommand{\thetable}{\arabic{table}}
\numberwithin{equation}{section}
\renewcommand{\theequation}{\Alph{section}\arabic{equation}}

\section{\texorpdfstring{Crossing root and uniqueness for total ergotropy}{Crossing root and uniqueness for total ergotropy}}
\label{app:total_crossing_derivation}

In this appendix, we detail the algebraic steps leading to the candidate dimensionless crossing root $s^\ast$ in Eq.~\eqref{eq:s_star_total}. The crossing condition for the total ergotropy is given by
\begin{equation}
    r_1 - r_2 = (A_2 - A_1)s,
    \label{eq:app_crossing_start}
\end{equation}
where $r_j^2 = (z_\infty + A_j s)^2 + C_{j,0}^2 s$ with $A_j = z_{j,0} - z_\infty$. Squaring both sides of Eq.~\eqref{eq:app_crossing_start} gives
\begin{equation}
    r_1^2 + r_2^2 - 2r_1 r_2 = (A_2 - A_1)^2 s^2.
\end{equation}
Rearranging terms to isolate the remaining mixed term $2r_1 r_2$ and substituting the explicit polynomial forms for $r_j^2$, we obtain an equation linear in $r_1 r_2$. Squaring the equation a second time to completely remove the square roots, and the high-order $s^2$ terms identically vanish. We obtain the following linear condition with respect to $s$
\begin{equation}
\label{eq:app_linear_condition}
(A_2 - A_1) \Big( (C_{1,0}^2 - C_{2,0}^2)z_\infty + (C_{1,0}^2 A_2 - C_{2,0}^2 A_1)s \Big) = \frac{(C_{1,0}^2 - C_{2,0}^2)^2}{4}.
\end{equation}
Assuming the nondegenerate case $A_1 \neq A_2$ and excluding a zero coefficient for $s$, namely $C_{2,0}^2 A_1 - C_{1,0}^2 A_2 \neq 0$, we isolate the root $s^\ast$
\begin{equation}
    s^\ast = \frac{(C_{1,0}^2 - C_{2,0}^2)\big((C_{1,0}^2 - C_{2,0}^2) + 4z_\infty(A_1 - A_2)\big)}{4(A_1 - A_2)(C_{2,0}^2 A_1 - C_{1,0}^2 A_2)}.
    \label{eq:app_s_star_a}
\end{equation}
Finally, substituting the definitions $A_j = z_{j,0} - z_\infty$ directly recovers the closed form presented in Eq.~\eqref{eq:s_star_total} of the main text. Note that because the derivation involves repeated squaring operations, the resulting root $s^\ast$ must be substituted back into the original condition~\eqref{eq:app_crossing_start} to verify that it is a true physical time rather than a mathematical artifact.

We now prove that the total ergotropy admits at most one finite-time crossing at positive ergotropy under the reference GAD dynamics. We denote the common ergotropy at the crossing by $\mathcal W^\ast>0$,
\begin{equation}
    \mathcal{W}_1(s^\ast)=\mathcal{W}_2(s^\ast)
    \equiv\mathcal{W}^\ast>0,\qquad 0<s^\ast<1.
    \label{eq:app_common_ergotropy}
\end{equation}
Using $\mathcal{W}^\ast=\omega\left(r_j(s^\ast)+z_j(s^\ast)\right)/2$ and $r_j^2(s^\ast)=z_j^2(s^\ast)+C_{j,0}^2s^\ast$, we eliminate $r_j(s^\ast)$ to obtain
\begin{equation}
    (\mathcal{W}^\ast)^2
    -\omega z_j(s^\ast)\mathcal{W}^\ast
    =\frac{\omega^2}{4}C_{j,0}^2s^\ast.
    \label{eq:app_crossing_identity}
\end{equation}
Subtracting this relation for $j=1,2$ and using $z_1(s)-z_2(s)=(z_{1,0}-z_{2,0})s$, we find, for $z_{1,0}\ne z_{2,0}$,
\begin{equation}
    \mathcal{W}^\ast
    =\frac{\omega(C_{2,0}^2-C_{1,0}^2)}
    {4(z_{1,0}-z_{2,0})}.
    \label{eq:app_crossing_q}
\end{equation}
This recovers Eq.~\eqref{eq:ergotropy_at_crossing} and shows that the common ergotropy at any crossing is uniquely determined by the initial states.

To establish the uniqueness of the crossing time, we substitute $z_j(s^\ast)=z_\infty+A_js^\ast$ into Eq.~\eqref{eq:app_crossing_identity}, yielding
\begin{equation}
    \mathcal{W}^\ast
    (\mathcal{W}^\ast-\omega z_\infty)
    =
    \left(
    \omega A_j\mathcal{W}^\ast
    +\frac{\omega^2}{4}C_{j,0}^2
    \right)s^\ast.
    \label{eq:app_unique_crossing_linear}
\end{equation}
Since $\mathcal{W}^\ast$ is fixed by the initial states, this is a linear equation in $s^\ast$ with constant coefficients. Moreover, its left-hand side is strictly positive for $\mathcal{W}^\ast>0$ and $z_\infty<0$. Therefore, the equation has at most one solution for $s^\ast\in(0,1)$. Since $s=e^{-\Gamma t}$ is one-to-one, the total ergotropy admits at most one finite-time crossing at positive ergotropy.

Finally, we consider the degenerate cases. For $z_{1,0}=z_{2,0}$, the two states have identical population dynamics, and their ergotropy ordering is fixed by the initial coherence ordering. For $z_{1,0}\ne z_{2,0}$ but $C_{1,0}=C_{2,0}$, Eq.~\eqref{eq:app_crossing_q} excludes any positive-ergotropy crossing. If both initial coherences vanish, the ergotropies can merge at zero once both states become population-passive, but their ordering never reverses. Hence, none of these cases produces a Mpemba crossing.

\begin{figure}[t]
    \centering
    \includegraphics[width=\linewidth]{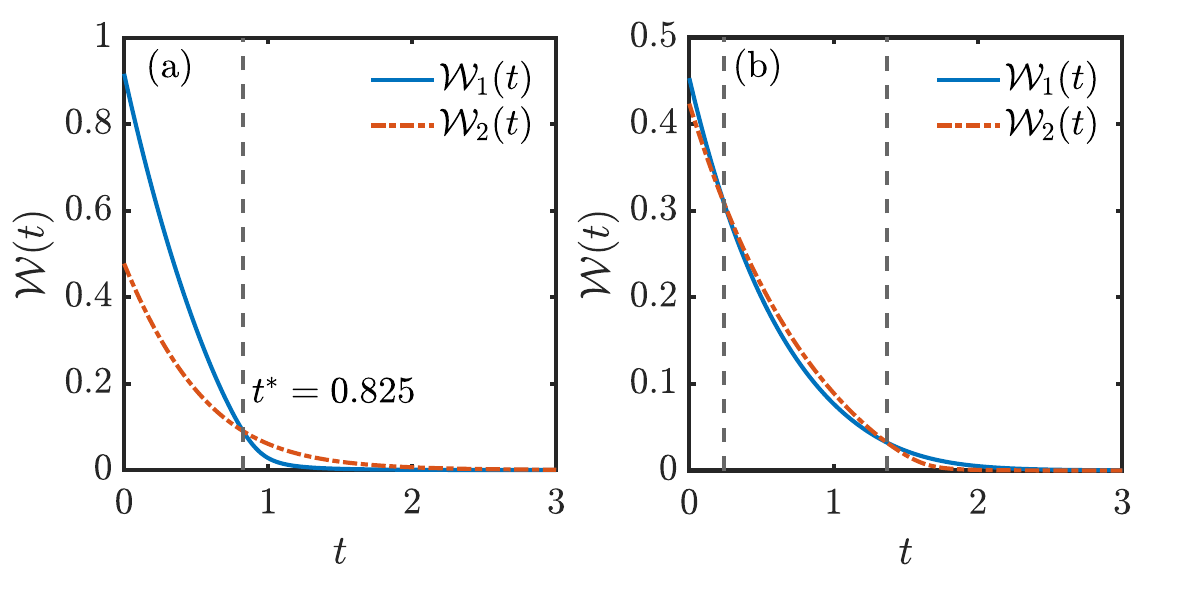}
    \caption{Total ergotropy under GAD with independent pure dephasing for $\omega=\Gamma=1$. Gray dashed lines indicate intersections. (a) Equal-rate case, $\gamma_\phi=\Gamma/2$: $z_\infty=-0.6$, $(z_{1,0},C_{1,0})=(0.90,0.25)$, and $(z_{2,0},C_{2,0})=(0.10,0.85)$, giving a persistent Mpemba crossing at $t^*\simeq0.8253$. (b) Strong-dephasing case, $\gamma_\phi=\Gamma$: $z_\infty=-0.1$, $(z_{1,0},C_{1,0})=(0.10,0.80)$, and $(z_{2,0},C_{2,0})=(0.40,0.20)$, giving a transient double ergotropy crossing at $t_1^*\simeq0.2417$ and $t_2^*\simeq1.3678$.}
    \label{fig:dephasing_crossings}
\end{figure}

\section{\texorpdfstring{Ergotropic crossings with independent pure dephasing}{Ergotropic crossings with independent pure dephasing}}
\label{app:pure_dephasing}

To examine whether the fixed relation between population and coherence decay rates is essential, we add an independent Markovian pure-dephasing channel with rate $\gamma_\phi\geq0$, identical for both initial states:
\begin{equation}
    \dot\rho=-i[H_B,\rho]
    +\gamma_\downarrow\mathcal D(\sigma_-)\rho
    +\gamma_\uparrow\mathcal D(\sigma_+)\rho+\frac{\gamma_\phi}{2}\mathcal D(\sigma_z)\rho.
    \label{eq:dephasing_master}
\end{equation}
With the dissipator convention in Eq.~\eqref{eq:GAD_master_equation}, the population inversion evolves as identical to Eq. \eqref{eq:z_solution}. And the coherence evolves as
\begin{equation}
C(t)=C_0e^{-(\Gamma/2+\gamma_\phi)t}.
\end{equation}
Pure dephasing thus changes only the coherence decay rate, preserving the population dynamics and thermal fixed point.

We next examine whether the single-crossing structure of the reference GAD model is altered by the additional pure dephasing. For convenience, we set $s=e^{-\Gamma t}$, and introduce the dimensionless dephasing parameter 
\begin{equation}
\nu=\frac{2\gamma_\phi}{\Gamma}. 
\end{equation}
So that $C_j^2(s)=C_{j,0}^2s^{1+\nu}$. Following a procedure similar to that in Appendix~\ref{app:total_crossing_derivation}, we denote the common positive ergotropy at a finite-time crossing by $\mathcal W_1(s^\ast)=\mathcal W_2(s^\ast)=\mathcal W^\ast>0$. Using the ergotropy definition and the identity $r_j^2(s^\ast)=z_j^2(s^\ast)+C_{j,0}^2(s^\ast)^{1+\nu}$,we have
\begin{equation}
    (\mathcal W^\ast)^2
    -\omega z_j(s^\ast)\mathcal W^\ast
    =\frac{\omega^2}{4}C_{j,0}^2(s^\ast)^{1+\nu},
    \qquad j=1,2.
    \label{eq:dephasing_crossing_identity}
\end{equation}
Subtracting this relation for $j=1,2$ and using $z_1(s)-z_2(s)=(z_{1,0}-z_{2,0})s$, we obtain, for $z_{1,0}\neq z_{2,0}$,
\begin{equation}
    \mathcal W^\ast
    =\frac{\omega(C_{2,0}^2-C_{1,0}^2)}
    {4(z_{1,0}-z_{2,0})}(s^\ast)^\nu.
    \label{eq:dephasing_crossing_value}
\end{equation}
For $\nu=0$, this reduces to Eq.~\eqref{eq:ergotropy_at_crossing} of the reference GAD model. For $\nu>0$, however, the common ergotropy also depends on the crossing time through $s^\ast$. A positive-ergotropy crossing therefore requires $(C_{2,0}^2-C_{1,0}^2)/(z_{1,0}-z_{2,0})>0$.

To determine the possible crossing times, we substitute Eq.~\eqref{eq:dephasing_crossing_value} into Eq.~\eqref{eq:dephasing_crossing_identity} and use $z_j(s)=z_\infty+A_js$, where $A_j=z_{j,0}-z_\infty$. Eliminating $\mathcal W^\ast$ yields the crossing equation
\begin{equation}
    s^\nu
    -\frac{4(z_{1,0}-z_{2,0})
    (C_{2,0}^2A_1-C_{1,0}^2A_2)}
    {(C_{2,0}^2-C_{1,0}^2)^2}s
    -\frac{4z_\infty(z_{1,0}-z_{2,0})}
    {C_{2,0}^2-C_{1,0}^2}=0,
\label{eq:dephasing_crossing_equation}
\end{equation}
with $0<s<1$. For simplicity, we denote the left-hand side of the equation as $F_\nu(s)$. Under the positive-ergotropy condition above, each root in this interval corresponds to a physical crossing. Unlike the reference GAD case, this equation is generally nonlinear in $s$ for $\nu\neq0,1$, allowing the number of crossings to change.

To determine the possible number of crossings, we evaluate the curvature of $F_\nu(s)$,
\begin{equation}
    F_\nu''(s)=\nu(\nu-1)s^{\nu-2}.
    \label{eq:dephasing_curvature}
\end{equation}
For $z_\infty<0$, the positive-ergotropy condition implies $F_\nu(0^+)>0$ for all $\nu\geq0$. When $\nu=0,1$, the crossing equation is linear and admits at most one root. For $0<\nu<1$, $F_\nu''(s)<0$, so the function is strictly concave and, together with $F_\nu(0^+)>0$, can have at most one root in $0<s<1$. In contrast, for $\nu>1$, $F_\nu''(s)>0$ and the function is strictly convex, allowing at most two roots. Thus, sufficiently strong pure dephasing can permit two distinct finite-time ergotropy crossings, as illustrated below.
 
Having established the possible number of crossings, we next examine whether the Mpemba-occurrence criterion in Eq.~\eqref{eq:total_mpemba_criterion} remains valid for the extended dynamics. For any finite $\gamma_\phi$ and nonzero initial coherence, the long-time ergotropy obeys
\begin{equation}
\mathcal W_j(t)\simeq\frac{\omega C_{j,0}^2}{4|z_\infty|}
e^{-(\Gamma+2\gamma_\phi)t}.
\label{eq:dephasing_asymptotic}
\end{equation}
For an initially diagonal state, the ergotropy vanishes once the state becomes population-passive. Thus, as in the reference GAD model, the initial ergotropy depends jointly on population inversion and coherence, whereas its asymptotic ordering is determined solely by the initial coherence. Consequently, the opposite-ordering condition in Eq.~\eqref{eq:total_mpemba_criterion} guarantees at least one finite-time ergotropy crossing. Combined with the root-count analysis above, which permits at most two intersections, this condition implies exactly one sign-changing crossing and hence a persistent reversal. Therefore, Eq.~\eqref{eq:total_mpemba_criterion} remains necessary and sufficient for the ergotropic Mpemba effect in the GAD model with an additional pure-dephasing channel.

These results are illustrated in Fig.~\ref{fig:dephasing_crossings}. At $\gamma_\phi=\Gamma/2$ ($\nu=1$), the population deviation and coherence both decay at rate $\Gamma$, yet panel~(a) shows a persistent ergotropic Mpemba crossing for the same initial states as Fig.~\ref{fig:energy_total_mpemba}. For stronger dephasing ($\nu=2$), panel~(b) exhibits two finite-time intersections, with $\mathcal W_1-\mathcal W_2$ changing sign from positive to negative and back to positive. This restores the initial ordering and constitutes a transient double ergotropy crossing. Multiple crossings have also been studied in Refs.~\cite{li2025ergotropic,sapui2026ergotropicmpemba,PhysRevA.110.022213}, however, the transient double crossing considered here is excluded from the Mpemba effect by the definition in Sec.~\ref{subsec:mpemba_def}. Both examples satisfy $z_{j,0}>z_\infty$. These results show that unequal population and coherence decay rates are not required for a persistent ergotropic Mpemba reversal. The decay-rate ratio controls the crossing time and, under sufficiently strong dephasing, can additionally permit transient double ergotropy crossings.

\section{Relationship between passive-state-energy nonmonotonicity and the Mpemba effect}
\label{app:passive_monotonicity}

In this appendix, we analyze the monotonicity of the passive-state energy $E_{\rm pas}(t)$ under the generalized-amplitude-damping dynamics and investigate its relation to the total-ergotropy Mpemba effect. 

For the single-qubit battery, the passive-state energy is given by
\begin{equation}
    E_{{\rm pas},j}(t) = \frac{\omega}{2}\left(1 - r_j(t)\right), 
    \label{eq:E_pas_def}
\end{equation}
where $r_j(t) = \sqrt{z_j^2(t) + C_j^2(t)}$. Using the dimensionless time variable $s = e^{-\Gamma t}$ and the initial relaxation amplitude $A_j = z_{j,0} - z_\infty$, the squared radius can be expressed as $r_j^2(s) = (z_\infty + A_j s)^2 + C_{j,0}^2 s$. Taking the time derivative and using $ds/dt = -\Gamma s$, we obtain
\begin{equation}
    \frac{dE_{{\rm pas},j}}{dt} = \frac{\omega \Gamma s}{4 r_j(s)} \big( C_{j,0}^2 + 2 A_j (z_\infty + A_j s) \big). 
    \label{eq:dE_pas_dt}
\end{equation}
Recognizing that $z_j(s) = z_\infty + A_j s$, the sign of the derivative is entirely determined by the linear function
\begin{equation}
    N_j(s) = C_{j,0}^2 + 2 A_j z_j(s).
\end{equation}
Because $z_j(s)$ decays monotonically from $z_{j,0}$ to $z_\infty$, $N_j(s)$ exhibits a constant slope with respect to $s$. Thus, the passive-state energy can possess at most one extremum during the dynamical evolution. The dynamical behavior falls into one of three categories:
\begin{enumerate}
    \item[(i)] \textit{Monotonically increasing:} If $N_j(0) \ge 0$, then $dE_{{\rm pas},j}/dt \ge 0$ universally. This requires $C_{j,0}^2 + 2 A_j z_\infty \ge 0$.
    \item[(ii)] \textit{Monotonically decreasing:} If $N_j(1) \le 0$, then $dE_{{\rm pas},j}/dt \le 0$ universally. This is equivalent to $C_{j,0}^2 + 2 A_j z_{j,0} \le 0$.
    \item[(iii)] \textit{Nonmonotonic (increasing then decreasing):} If $N_j(0) < 0 < N_j(1)$, the passive-state energy exhibits a local maximum. The necessary and sufficient condition for this nonmonotonicity is
    \begin{equation}
        C_{j,0}^2 + 2 z_\infty A_j < 0 < C_{j,0}^2 + 2 z_{j,0} A_j. 
        \label{eq:non_monotonic_cond}
    \end{equation}
\end{enumerate}

The total ergotropy is defined as $\mathcal{W}_j(t) = E_j(t) - E_{{\rm pas},j}(t)$. At the exact crossing time $t^\ast$, the ergotropy difference vanishes ($\mathcal{W}_1(t^\ast)-\mathcal{W}_2(t^\ast) = 0$), which enforces the energetic constraint
\begin{equation}
     E_1(t^\ast)- E_2(t^\ast) =  E_{{\rm pas},1}(t^\ast) - E_{{\rm pas},2}(t^\ast).
\end{equation}
This shows that the difference in passive-state energies can compensate the stored-energy difference at the ergotropy crossing.

However, the occurrence of the total-ergotropy Mpemba effect is inherently a sorting problem governed by the condition
\begin{equation}
  \left( \mathcal{W}_1(0) - \mathcal{W}_2(0) \right) \left( C_{1,0} - C_{2,0} \right) < 0.  
\end{equation}
In contrast, the nonmonotonicity of $E_{{\rm pas},j}(t)$ is strictly a single-state property. Specifically, regardless of whether the passive-state energies of the two states exhibit monotonic or nonmonotonic evolution, the total-ergotropy Mpemba effect may or may not emerge. We therefore conclude that the nonmonotonicity of the passive-state energy is neither a sufficient nor a necessary condition for the ergotropic Mpemba effect. 

\section{Derivation of dynamical regimes and reversal rates}
\label{app:derivation_of_domain}

In this appendix, we provide the detailed analytical derivations for the dynamical regime partitions and the exact reversal rates evaluated at the dimensionless crossing root $s^\ast$ (equivalently, at the physical crossing time $t^\ast$). Consistent with the main text, we adopt the parameter definitions $\Delta z_0 = z_{1,0} - z_{2,0} > 0$, $\Delta C = C_{2,0}^2 - C_{1,0}^2 > 0$, and the initial relaxation amplitude $A_j = z_{j,0} - z_\infty > 0$.

\subsection{Algebraic conditions for regime partitions}

The dynamical regimes are partitioned by comparing the exact dimensionless crossing root $s^\ast$ with the characteristic zero-inversion points $s_{z,j} = -z_\infty / A_j$. By directly subtracting $s_{z,j}$ from the closed-form expression of $s^\ast$, we obtain
\begin{subequations}
\begin{align}
    s^\ast - s_{z,1} &= \frac{(\Delta C)^2 A_1 + 4 C_{1,0}^2 z_\infty (\Delta z_0)^2}{4 \Delta z_0 A_1 (C_{2,0}^2 A_1 - C_{1,0}^2 A_2)}, \\
    s^\ast - s_{z,2} &= \frac{(\Delta C)^2 A_2 + 4 C_{2,0}^2 z_\infty (\Delta z_0)^2}{4 \Delta z_0 A_2 (C_{2,0}^2 A_1 - C_{1,0}^2 A_2)}.
\end{align}
\end{subequations}
For the Case~1 configuration $z_{1,0}>z_{2,0}$ and $C_{1,0}<C_{2,0}$, the common denominator is rigorously positive. Thus, the sign of the difference is entirely determined by the corresponding numerator. Correspondingly, we have the analytical conditions for the three characteristic regimes presented in the main text:
\begin{enumerate}
    \item[(i)] Regime I ($t^\ast<t_{z,2}<t_{z,1}$, equivalently $s^\ast > s_{z,2}>s_{z,1}$): The crossing occurs before both states transition to the passive sector, requiring a positive numerator for State 2
    \begin{equation}
        (\Delta C)^2 A_2 > -4 C_{2,0}^2 z_\infty (\Delta z_0)^2.
    \end{equation}

    \item[(ii)] Regime II ($t_{z,2}<t^\ast<t_{z,1}$, equivalently $s_{z,1} < s^\ast < s_{z,2}$): The mixed active--passive crossing requires the two conditions
    \begin{subequations}
    \begin{align}
        (\Delta C)^2 A_1 > -4 C_{1,0}^2 z_\infty (\Delta z_0)^2, \\
        (\Delta C)^2 A_2 < -4 C_{2,0}^2 z_\infty (\Delta z_0)^2.
    \end{align}
    \end{subequations}
    
    \item[(iii)] Regime III ($t^\ast>t_{z,1}>t_{z,2}$, equivalently $s^\ast < s_{z,1}<s_{z,2}$): The crossing occurs after both states have fully entered the passive sector, requiring a negative numerator for State 1
    \begin{equation}
        (\Delta C)^2 A_1 < -4 C_{1,0}^2 z_\infty (\Delta z_0)^2.
    \end{equation}
\end{enumerate}

\subsection{Sign analysis of reversal rates}

Following the definitions established in Sec.~\ref{subsec:formulation}, direct differentiation yields the general analytical expressions for the reversal rates
\begin{subequations}
\begin{align}
    D_{\text{inc}} &= \omega \Gamma s^\ast \big( A_1 \Theta\left( z_1(s^\ast) \right) - A_2 \Theta\left( z_2(s^\ast) \right) \big), \\
    D_{\text{coh}} &= \frac{\omega \Gamma s^\ast}{2} (K_1^\ast - K_2^\ast) = \frac{\omega \Gamma s^\ast}{2} \mathcal{K}^\ast,
\end{align}
\end{subequations}
where the kinematic factor $K_j^\ast$ is defined by
\begin{equation}
    K_j^\ast = \frac{A_j z_j(s^\ast) + C_{j,0}^2/2}{r_j(s^\ast)} - A_j \text{sgn}\left( z_j(s^\ast) \right). \label{eq:app_K_factor}
\end{equation}
Here, $\Theta\left(\cdot\right)$ is the Heaviside step function ($\Theta\left(z\right)=1$ for $z>0$, and $0$ otherwise) and $\text{sgn}\left(\cdot\right)$ is the sign function. Because these two functions depend entirely on the active or passive sectors of the quantum batteries at $t^\ast$, we evaluate them piecewise across the three regimes.

In Regime I, both states reside in the active sector ($z_j(s^\ast)>0$), yielding
\begin{subequations}
    \begin{gather}
        \Theta\left(z_1(s^\ast)\right) = \Theta\left(z_2(s^\ast)\right) = 1, \\ \text{sgn}\left(z_1(s^\ast)\right) = \text{sgn}\left(z_2(s^\ast)\right) = +1.
    \end{gather}
\end{subequations}
Consequently, the incoherent reversal rate evaluates to $D_{\text{inc}}^{\text{I}} = \omega \Gamma s^\ast \Delta z_0 > 0$. 
The sign of the coherent reversal rate is governed by $\mathcal{K}^{\text{I}}$. In this active regime, the individual kinematic factors simplify to
\begin{equation}\label{eq:active_Kj}
    K_j^\ast = \frac{A_j z_j(s^\ast) + C_{j,0}^2/2}{r_j(s^\ast)} - A_j = \frac{C_{j,0}^2(q - 2 A_j s^\ast)}{q^2 + C_{j,0}^2 s^\ast},
\end{equation}
where 
\begin{equation}
q = r_j(s^\ast) + z_j(s^\ast) = \frac{\Delta C}{2\Delta z_0} > 0
\end{equation}
is the crossing constant. We can then obtain the explicit expression for $\mathcal{K}^{\text{I}}$
\begin{equation}
    \mathcal{K}^{\text{I}} = \frac{\mathcal{N}^{\text{I}}(s^\ast)}{(q^2+C_{1,0}^2 s^\ast)(q^2+C_{2,0}^2 s^\ast)},
\end{equation}
with the numerator defined as
\begin{equation}
\mathcal{N}^{\text{I}}(s^\ast) = -2C_{1,0}^2 C_{2,0}^2 \Delta z_0 (s^\ast)^2 + 2q^2(C_{2,0}^2 A_2 - C_{1,0}^2 A_1)s^\ast - q^3 \Delta C.
\end{equation}
Since the denominator of $\mathcal{K}^{\text{I}}$ is strictly positive, we have $\text{sgn}\left(\mathcal{K}^{\text{I}}\right) = \text{sgn}\left(\mathcal{N}^{\text{I}}(s^\ast)\right)$. Noting that $\mathcal{N}^{\text{I}}(s)$ is a downward-opening quadratic polynomial, the mathematical condition for coherent ergotropy to actively drive the crossing ($\mathcal{K}^{\text{I}} > 0$) is
\begin{equation}
    C_{2,0}^2 A_2 - C_{1,0}^2 A_1 > 2\Delta z_0 C_{1,0} C_{2,0}, \quad s_- < s^\ast < s_+,
\end{equation}
where $s_-$ and $s_+$ denote the real roots of $\mathcal{N}^{\text{I}}(s) = 0$.

Next, we consider Regime II. During this intermediate phase, the operational sectors diverge
\begin{subequations}
    \begin{gather}
        \Theta\left(z_1(s^\ast)\right) = 1, \quad \Theta\left(z_2(s^\ast)\right) = 0,\\ \text{sgn}\left(z_1(s^\ast)\right) = +1, \quad \text{sgn}\left(z_2(s^\ast)\right) = -1.
    \end{gather}
\end{subequations}
This yields the incoherent reversal rate $D_{\text{inc}}^{\text{II}} = \omega \Gamma s^\ast A_1 > 0$, confirming that incoherent ergotropy actively drives the crossing. For the coherent reversal rate, $K_1^\ast$ retains the active form in Eq.~\eqref{eq:active_Kj}, while $K_2^\ast$ transitions to the passive form
\begin{equation}
    K_2^\ast = \frac{q(2 A_2 q + C_{2,0}^2)}{q^2 + C_{2,0}^2 s^\ast}.
\end{equation}
Subtracting the two factors yields
\begin{equation}
    \mathcal{K}^{\text{II}} = -\frac{\mathcal{N}^{\text{II}}(s^\ast)}{(q^2 + C_{1,0}^2 s^\ast)(q^2 + C_{2,0}^2 s^\ast)},
\end{equation}
with
\begin{equation}
    \mathcal{N}^{\text{II}}(s^\ast) = \Delta C q^3 + 2 A_2 q^4  + 2 C_{1,0}^2(A_1 + A_2)q^2 s^\ast + 2 C_{1,0}^2 C_{2,0}^2 A_1 (s^\ast)^2.
\end{equation}
Because every individual parameter in the polynomial is strictly positive, it is manifestly clear that $\mathcal{N}^{\text{II}}(s^\ast) > 0$. Thus, $D_{\text{coh}}^{\text{II}} < 0$, rigorously proving that coherence inherently suppresses the crossing in Regime II.

Finally, in Regime III, both states have fully entered the passive sector
\begin{subequations}
\begin{align}
&\Theta\left(z_1(s^\ast)\right) = \Theta\left(z_2(s^\ast)\right) = 0,\\
&\text{sgn}\left(z_1(s^\ast)\right) = \text{sgn}\left(z_2(s^\ast)\right) = -1.
\end{align}
\end{subequations}
This directly leads to $D_{\text{inc}}^{\text{III}} = 0$. The individual kinematic factors both adopt the passive form
\begin{equation}
    K_j^\ast = \frac{q(2 A_j q + C_{j,0}^2)}{q^2 + C_{j,0}^2 s^\ast}.
\end{equation}
Taking their difference, we obtain
\begin{equation}
    \mathcal{K}^{\text{III}} = \frac{2 q^2 s^\ast (C_{2,0}^2 \Delta z_0 + A_2 \Delta C)}{(q^2 + C_{1,0}^2 s^\ast)(q^2 + C_{2,0}^2 s^\ast)}.
\end{equation}
Given the Case~1 Mpemba-active configuration, the numerator is strictly positive. Therefore, $\mathcal{K}^{\text{III}} > 0$, proving that the late-stage reversal is purely driven by coherent ergotropy.

\end{appendix}


\end{document}